\documentclass[12pt]{article}
\pdfoutput=1
\usepackage{hyperref}
\usepackage{amsmath,amssymb,amsthm,amscd}
\usepackage{mathtools}
\usepackage{bm}
\usepackage{mathrsfs}
\usepackage{graphicx}
\usepackage{placeins}
\usepackage{tikz}
\hypersetup{hidelinks}

\newcommand{\dd}{\mathrm{d}}

\newcommand{\Tr}{\textrm{Tr}}

\newcommand{\be}{\begin{equation}}
\newcommand{\ee}{\end{equation}}
\newcommand{\ba}{\begin{aligned}}
\newcommand{\ea}{\end{aligned}}

\numberwithin{equation}{section}

\begin{document}
\hypersetup{pageanchor=false}
\begin{titlepage}
\rightline{\small USTC-ICTS/PCFT-26-109}
\vskip 0.6 cm
\begin{center}
{\Large\bfseries Lanczos Coefficients:\\[4pt]
Precision Numerics and Perturbation Theory\par}
\end{center}
\vskip 0.5 cm
\renewcommand{\thefootnote}{\fnsymbol{footnote}}
\vskip 30pt
\centerline{{\large\rm Bao-ning Du\footnote{baoningdu@nudt.edu.cn}\textsuperscript{a}
\quad and\quad Min-xin Huang\footnote{minxin@ustc.edu.cn}\textsuperscript{b,c}}}
\vskip .5cm \vskip 20pt
\begin{center}
{\textsuperscript{a}College of Science, National University of Defense Technology,\\ \vskip 0.1cm
Changsha, Hunan 410073, China}
\\ \vskip 0.3cm
{\textsuperscript{b}Interdisciplinary Center for Theoretical Study,\\ \vskip 0.1cm
University of Science and Technology of China, Hefei, Anhui 230026, China}
\\ \vskip 0.3cm
{\textsuperscript{c}Peng Huanwu Center for Fundamental Theory,\\ \vskip 0.1cm
Hefei, Anhui 230026, China}
\end{center}
\setcounter{footnote}{0}
\renewcommand{\thefootnote}{\arabic{footnote}}
\vskip 40pt
\begin{abstract}
Krylov complexity of a quantum system is determined by the growth of the Lanczos coefficients. 
For the harmonic oscillator, the Lanczos chain of the position
operator ends after two sites. A weak perturbation $gx^4$ extends it
to infinitely many blocks of $2,4,6,\ldots$ sites. The Lanczos
coefficients $b_{k(k+1)}$ between blocks vanish linearly with $g$
for $k\geq1$, while the internal coefficients approach
temperature-independent limits. Taking $g\to0^+$ before $n\to\infty$,
we find that the first coefficient in a large block nearly reaches
the $4\sqrt n$ upper envelope and the second is exponentially small.
At fixed $g>0$ the coefficients are unbounded. In two Calabi--Yau models, $e^x$ has finite Wightman
norm precisely for $\beta>2$. High-precision numerics show nearly
linear growth  over the resolved range.  For the PT-symmetric
negative quartic, the same coordinate and spectrum give $b_1\to2$
in the contour metric and $b_1\sim2e^{-\beta}\sqrt{|g|}$ in the
Jones--Mateo metric.
\end{abstract}

\end{titlepage}
\hypersetup{pageanchor=true}
\vfill \eject
\newpage
\baselineskip=16pt
\tableofcontents

\section{Introduction}\label{sec:introduction}

The recursion introduced by Lanczos~\cite{Lanczos1950} has long been
a powerful method for computing dynamical correlation
functions~\cite{ViswanathMuller1994}. A particularly fruitful insight
of Parker, Cao, Avdoshkin, Scaffidi and Altman~\cite{Parker2019} was
to use the growth of the recursion coefficients themselves to quantify
how rapidly an operator becomes complex. Their universal operator
growth hypothesis predicts linear growth of $b_n$ in generic
many-body systems, with a logarithmic correction in one spatial
dimension. A particular strength of this proposal is that it connects
the high-frequency tail of a measurable correlation function to the
spreading of an operator in real time.
This perspective has stimulated extensive work on Krylov
complexity~\cite{Barbon2019,Rabinovici2021}.

Balasubramanian, Caputa, Mag\'an and Wu~\cite{Balasubramanian2022}
made an elegant extension to quantum states. By asking which basis
minimizes the early-time spread of a wave function, they singled out
the Krylov basis on physical grounds. A remarkable feature of their
proposal is that the survival amplitude of a single state suffices to
reconstruct its spread complexity. Both proposals make questions
about complexity accessible through familiar observables. For reviews
of quantum complexity and Krylov methods, see
Refs.~\cite{Baiguera2025Review,Nandy2025,Rabinovici:2025otw}.

In this paper, with AI assistance, we first correct the numerically inaccurate calculations in our previous
work ~\cite{DuHuang2023}. We then pose  some new questions that are now addressable with the powerful AI tools.  
We  provide some exact and numerical results for these questions using perturbation method as well as extend
the analysis to negative coupling regime. 
For the harmonic oscillator, the position operator evolves entirely
within the two-dimensional space spanned by $x$ and $p$. An arbitrarily weak
quartic interaction opens up infinitely many new directions. How does
the operator reach them? In the Lanczos basis one can ask a more
precise question. Which Lanczos coefficients become small as the
interaction is turned off, and how fast do they vanish?
Two questions about the starting operator
accompany the weak-coupling problem. When does an unbounded operator
have a finite thermal norm? If the spectrum and the coordinate are
held fixed, how much can the choice of physical inner product affect
the chain?

For a Hamiltonian $H$, the Liouvillian $\mathcal L=[H,\,\cdot\,]$
generates the sequence $O,\mathcal LO,\mathcal L^2O,\ldots$.
Orthonormalization in the thermal inner product gives the Krylov basis
$\{\mathcal O_n\}$. The expansion of the normalized operator and its
Krylov complexity are
\begin{equation}\label{eq:intro-krylov}
 \mathcal O(t)=\sum_{n\geq0}i^n\varphi_n(t)\mathcal O_n,
 \qquad K(t)=\sum_{n\geq0}n|\varphi_n(t)|^2.
\end{equation}
The coefficients $b_n$ are the hopping amplitudes between sites $n-1$
and $n$. A small $b_n$ slows propagation across that link, even if its
neighbors are large. For quantum states,
Balasubramanian, Mag\'an and Wu studied the statistics of the
corresponding Lanczos coefficients in random matrix theory and
their role in late-time spreading~\cite{Balasubramanian:2022dnj,Balasubramanian:2023kwd}.
Balasubramanian, Caputa and Sim\'on~\cite{Balasubramanian:2025xkj}
also examined how the Krylov basis responds to changes in the initial
state or the Hamiltonian.

For the Wightman inner product at inverse temperature $\beta$, the
transition $j\to i$ contributes a spectral line at
$\omega_{ij}=E_i-E_j$ with unnormalized weight
\[
 e^{-\beta(E_i+E_j)/2}|\langle i|O|j\rangle|^2.
\]
The $b_n$ are the off-diagonal recurrence coefficients of the
orthogonal polynomials for this measure~\cite{MuckYang2022}.
Camargo et al.~\cite{Camargo:2023eev} used the same thermal
inner product to study the position operator in circular and stadium
billiards. Vardian~\cite{Vardian:2024fsp} found linear growth of
Lanczos coefficients even in integrable one-matrix quantum mechanics.
In our examples we can examine the individual transitions that
produce the observed growth.

Even a very weak line can dominate a high moment through the factor
$|\omega|^{2n}$. In the pure quartic oscillator, Sadhasivam, Rost and
Althorpe~\cite{SadhasivamRostAlthorpe2026} showed that loss of
precision in small position matrix elements can mimic a Lanczos slope
close to $\pi/\beta$. An error of typical size $\varepsilon$ in such
an amplitude contributes a background of order $\varepsilon^2$ to
its squared modulus. For transitions from low to high energies the
thermal weight then produces a tail of order
$\varepsilon^2e^{-\beta|\omega|/2}$. A finite spectral cutoff can
turn the resulting apparent rise into a plateau. Camargo et al.~\cite{Camargo:2022rnt}
observed such saturation in scalar field theory with a hard cutoff.
These effects motivate separate checks of precision, basis size and energy cutoff
in revisiting our earlier calculations.

In Section~\ref{sec:cy} we show that $e^x$ has finite Wightman norm
precisely for $\beta>2$ in the local $\mathbb P^1\times\mathbb P^1$
and $\mathbb P^2$ models. The result follows from the discrete
symmetries of the quantized mirror curves~\cite{DuHuangZeng2022}
and their spectral asymptotics~\cite{Laptev2016}. At $\beta=3,4$
the revised $e^x$ coefficients grow nearly linearly over the range
we can resolve. The revised quartic curves bend and oscillate, and
the high plateau of Ref.~\cite{DuHuang2023} disappears.

Our main analytical result concerns the position operator for
$H_g=p^2+x^2+gx^4$ in Section~\ref{sec:quartic}. Perturbation theory
gives the level shifts~\cite{BenderWu1969} and the leading matrix
elements for transitions across any odd number of
levels~\cite[Eqs.~(5.4)--(5.6)]{JaeckelSchenk2018}.
Sen and Phillips~\cite{SenPhillips1995} studied the odd harmonics
in the classical thermal recursion. We find that the splitting of
the quantum transition frequencies and the appearance of higher
harmonics together determine the entire limiting Lanczos chain.

In a Heisenberg spin chain, Loizeau and Bu\v{c}a~\cite{Loizeau:2026wvf}
showed that a weak staggered field couples a two-dimensional Krylov
subspace to the rest of the chain. In the quartic oscillator we find
an infinite sequence of weak links separating blocks of $2k+2$ sites,
$k=0,1,\ldots$.
The Lanczos coefficient connecting blocks $k-1$ and $k$ is
$b_{N_k}=gC_k\operatorname{csch}\beta+O(g^2)$, where $N_k=k(k+1)$
and $k\geq1$. Within each block, a finite spectral measure gives
temperature-independent limits $\bar b_n=\lim_{g\to0^+}b_n(g,\beta)$
at fixed $n$ and $\beta$. The first two internal coefficients have
very different large-$k$ behavior,
\[
 \bar b_{N_k+1}\sim 4k,\qquad
 \bar b_{N_k+2}\sim48\sqrt{2\pi}\,4^{-k}.
\]
Thus a coefficient near the $4\sqrt n$ upper envelope is followed immediately
by an exponentially small one. The order of limits matters. At $g=0$ the
chain ends after two sites. For every fixed $g>0$ it is infinite
and $\sup_n b_n=\infty$, as we show independently of perturbation
theory. Its growth rate at fixed coupling remains open.

Section~\ref{sec:ptquartic} turns to the PT-symmetric oscillator at
$g=-s<0$. Its real spectrum~\cite{BuslaevGrecchi1993,BenderBoettcher1998,Shin2002}
can also be obtained from a Hermitian double
well~\cite{Andrianov1982,BuslaevGrecchi1993,JonesMateo2006}.
Kattel, Tang and Andrei~\cite{KattelTangAndrei2026} have shown how
local probes in isospectral fermion chains can exhibit very different
operator growth. Here we hold the multiplication operator $z$ fixed
and compare two positive inner products for the same oscillator.
In the contour metric its leading spectral lines at $\pm2$ have equal
weights. In the Jones--Mateo metric almost all the weight lies near
$+2$. The corresponding frequency widths tend to $2$ and to zero,
respectively. Transforming the Hamiltonian, operator and inner product
together would preserve every transition weight. We summarize our
results in Section~\ref{sec:conclusions}.

\section{Calabi--Yau quantum mechanics}\label{sec:cy}

We consider the local $\mathbb P^1\times\mathbb P^1$ and local
$\mathbb P^2$ models, with the same conventions as
\cite{DuHuang2023}:
\begin{align}
 A_{F_0}=e^{H_{F_0}}&=e^x+e^{-x}+e^p+e^{-p},
 \label{eq:f0-hamiltonian}\\
 A_{\mathbb P^2}=e^{H_{\mathbb P^2}}&=e^x+e^p+e^{-x-p},
 \qquad [x,p]=i\hbar,\qquad \hbar=1.
 \label{eq:p2-hamiltonian}
\end{align}
The notation $F_0$ abbreviates $\mathbb P^1\times\mathbb P^1$.
These Hamiltonians arise from quantized mirror curves. Exact quantization
conditions for their spectra were proposed in \cite{WangZhangHuang2015},
and a numerical bootstrap for their eigenvalues was developed in
\cite{DuHuangZeng2022}. The Lanczos calculation also requires the
matrix elements of the initial operator between energy eigenstates.
All exponentials are defined by spectral calculus for the indicated
self-adjoint linear combinations.  The Hamiltonian generating the Liouvillian is
$H=\log A$.

\subsection{Thermal inner product and admissible initial operators}
\label{subsec:normalization}

We use the Wightman inner product
\begin{equation}\label{eq:wightman}
 (O_1|O_2)_\beta=
 \frac{\Tr\bigl(e^{-\beta H/2}O_1^\dagger
                         e^{-\beta H/2}O_2\bigr)}{Z_\beta},
 \qquad Z_\beta=\Tr e^{-\beta H},
\end{equation}
and take the unnormalized seed to be $O=x$ or $O=e^x$.
Whenever its norm is finite, the initial Lanczos operator is
$\mathcal O_0=O/\sqrt{(O|O)_\beta}$. We do not subtract the
thermal mean or project out the conserved diagonal part of $O$.
With $b_0=0$ and $\mathcal O_{-1}=0$, the Lanczos recursion for
$n\geq1$ is
\begin{equation}\label{eq:lanczos}
 \begin{aligned}
 a_{n-1}&=(\mathcal O_{n-1}|\mathcal L\mathcal O_{n-1})_\beta,\\
 R_n&=(\mathcal L-a_{n-1})\mathcal O_{n-1}-b_{n-1}\mathcal O_{n-2},
 \qquad b_n=\sqrt{(R_n|R_n)_\beta}.
 \end{aligned}
\end{equation}
If $b_n>0$, the next basis operator is $\mathcal O_n=R_n/b_n$.
For the self-adjoint seeds $x$ and $e^x$, the transitions $i\to j$
and $j\to i$ have equal weight. The resulting even measure gives
$a_n=0$ at every step. Section~\ref{sec:ptquartic} also uses seeds
for which the two weights differ.

Both operators $A$ have discrete spectra. Their quantum Weyl laws
give $N_A(\Lambda)\sim C(\log\Lambda)^2$ with $C>0$
\cite{Laptev2016}. Consequently,
\begin{equation}\label{eq:trace-class}
 \Tr A^{-t}<\infty\qquad\hbox{for every }t>0.
\end{equation}
Thus $Z_\beta$ is finite for every positive $\beta$. This fact does
not, however, ensure that an arbitrary unbounded operator has a
finite Wightman norm.

For $O=e^x$ we can determine the admissible temperatures exactly.
The real linear canonical transformations
\begin{equation}\label{eq:cy-symmetries}
 (x,p)\longmapsto(p,-x)\quad(F_0),\qquad
 (x,p)\longmapsto(p,-x-p)\quad(\mathbb P^2)
\end{equation}
cycle the four or three exponential terms in $A$, respectively.
In the usual Schr\"odinger representation their unitary
implementation follows from the Stone--von Neumann theorem;
these are metaplectic transformations~\cite{Folland1989}.
For local $\mathbb P^2$, Kashaev and Mari\~no~\cite{Kashaev:2015kha}
constructed the unitary operator that implements this threefold symmetry.

Let $U$ be such an implementer. Since $UAU^\dagger=A$, we can
choose a common energy--symmetry eigenbasis, diagonalizing $U$
within each degenerate energy eigenspace if necessary. All terms
in $A$ then have equal diagonal expectation values. As in the
bootstrap analysis of Ref.~\cite{DuHuangZeng2022}, we obtain
\begin{equation}\label{eq:diagonal-exponential}
 \langle j|e^x|j\rangle=\frac{e^{E_j}}{r},
 \qquad r=4\ (F_0),\qquad r=3\ (\mathbb P^2).
\end{equation}
Keeping only the diagonal terms of the nonnegative spectral sum gives
\begin{align}
 Z_\beta\|e^x\|_\beta^2
 &=\sum_{i,j}e^{-\beta(E_i+E_j)/2}
                    |\langle i|e^x|j\rangle|^2 \nonumber\\
 &\geq\frac1{r^2}\sum_j e^{(2-\beta)E_j}.
 \label{eq:divergence}
\end{align}
At $\beta=2$ each level contributes $1/r^2$ to this lower bound;
for $\beta<2$ the summands grow with energy. Therefore the norm
diverges for $0<\beta\leq2$.

Conversely, $0\leq e^x\leq A$ in quadratic-form order, so
$B=A^{-1/2}e^xA^{-1/2}$ extends to a bounded positive contraction.
For $a=(\beta-2)/4>0$, the Schatten H\"older inequality yields
\begin{equation}\label{eq:sufficiency}
 Z_\beta\|e^x\|_\beta^2
 =\|A^{-a}BA^{-a}\|_{\mathrm{HS}}^2
 \leq\Tr A^{-(\beta-2)}<\infty.
\end{equation}
Combining the two directions, we obtain
\begin{equation}\label{eq:normalization-criterion}
 \boxed{\ \|e^x\|_\beta<\infty\quad\Longleftrightarrow\quad\beta>2.\ }
\end{equation}
Thus the $e^x$ curves at $\beta=1,2$ in Figures 1--3 of
\cite{DuHuang2023} describe a seed normalized at finite cutoff;
its norm in the infinite-dimensional thermal operator space
diverges at these temperatures.

The seed $x$ is admissible for every $\beta>0$. Operator monotonicity
of the logarithm gives $-H\leq x\leq H$ for $F_0$ and
$-2H\leq x\leq H$ for $\mathbb P^2$. These inequalities are
understood in quadratic-form sense. The sandwich
$(H+1)^{-1/2}x(H+1)^{-1/2}$ is bounded, with norm at most two,
and the same Schatten estimate gives
\begin{equation}\label{eq:x-norm-bound}
 Z_\beta\|x\|_\beta^2
 \leq 4\Tr\bigl[(H+1)^2e^{-\beta H}\bigr]<\infty.
\end{equation}
All fixed-order Liouvillian moments are finite in the respective
admissible ranges: powers of $|E_i-E_j|$ can be absorbed into an
arbitrarily small decrease of $\beta$ that remains in the allowed range.

\subsection{Numerical method and convergence tests}\label{subsec:method}

Following Huang and Wang~\cite{Huang:2014eha}, we evaluate the matrix
elements in the full harmonic-oscillator basis before projecting onto
the first $N$ states. For canonical variables $[Q,P]=i$, the
matrix elements needed for a real exponential are
\begin{equation}\label{eq:exponential-matrix}
 \langle m|e^{tQ}|n\rangle
 =e^{t^2/4}\sqrt{\frac{\min(m,n)!}{\max(m,n)!}}
 \left(\frac{t}{\sqrt2}\right)^{|m-n|}
 L_{\min(m,n)}^{|m-n|}\left(-\frac{t^2}{2}\right).
\end{equation}
For $F_0$, the fourfold symmetry decomposes the oscillator basis
into sectors labeled by $n\bmod4$. Within a sector, the matrix
of $A_{F_0}$ is four times the corresponding block of $e^Q$.
For $\mathbb P^2$ we use the canonical variables
\begin{equation}\label{eq:p2-balanced}
 x=\kappa Q,\qquad p=-\frac{\kappa}{2}Q+\frac{1}{\kappa}P,
 \qquad \kappa^2=\frac{2}{\sqrt3}.
\end{equation}
The three exponential vectors then have equal lengths and angles
of $120$ degrees. The oscillator index modulo three labels the
symmetry sectors, within which $A_{\mathbb P^2}$ is three times
the block of $e^{\kappa Q}$. This change of variables preserves the
specified observable $x=\kappa Q$ and $\hbar=1$.

After diagonalizing $A$, we set $E_j=\log\lambda_j(A)$ and
transform the seed operator to the energy basis. Writing
$O_{ij}=\langle i|O|j\rangle$, the normalized thermal transition measure is
\begin{equation}\label{eq:spectral-measure}
 \dd\mu(\omega)=\frac{1}{S_O}
 \sum_{i,j}e^{-\beta(E_i+E_j)/2}|O_{ij}|^2
 \delta\bigl(\omega-(E_i-E_j)\bigr)\,\dd\omega,
 \qquad
 S_O=\sum_{i,j}e^{-\beta(E_i+E_j)/2}|O_{ij}|^2.
\end{equation}
The sums run over the energy spectrum. In a numerical truncation we
restrict both sums to the retained levels so the measure still has unit
mass. The Lanczos coefficients are its recurrence coefficients. We compute them by spectral Lanczos
recursion with two-pass full reorthogonalization, rather than by
extracting them from moment determinants.

In the energy basis, the Liouvillian multiplies each matrix element
by the transition frequency $\omega_{ij}=E_i-E_j$. We can therefore
generate the Krylov operators by evaluating polynomials at these
frequencies. In this subsection we denote the real polynomial of
degree $n$ associated with $\mathcal O_n$ by $P_n$, so that
\[
 (\mathcal O_n)_{ij}=P_n(\omega_{ij})(\mathcal O_0)_{ij}.
\]
By Eq.~\eqref{eq:spectral-measure}, the thermal inner product becomes
\[
 (\mathcal O_m|\mathcal O_n)_\beta
 =\int P_m(\omega)P_n(\omega)\,\dd\mu(\omega)
 =\delta_{mn}.
\]

We start with $P_{-1}=0$, $P_0=1$ and $b_0=0$. At step $n\geq1$,
we define the residual polynomial $r_n$ by
$R_n=r_n(\mathcal L)\mathcal O_0$. Equation~\eqref{eq:lanczos} then gives
\[
 \begin{aligned}
 a_{n-1}&=\int \omega P_{n-1}(\omega)^2\,\dd\mu(\omega),\\
 r_n(\omega)&=(\omega-a_{n-1})P_{n-1}(\omega)-b_{n-1}P_{n-2}(\omega).
 \end{aligned}
\]
In exact arithmetic $r_n$ is already orthogonal to
$P_0,\ldots,P_{n-1}$. To remove small overlaps introduced by
roundoff, we apply the projection
\[
 r_n(\omega)\longleftarrow r_n(\omega)-
 \sum_{j=0}^{n-1}P_j(\omega)
 \int P_j(\omega')r_n(\omega')\,\dd\mu(\omega')
\]
twice, using the updated residual on the second
pass~\cite[Appendix~C.1]{Rabinovici2021}. We then
compute $b_n$ and the polynomial for the next step from
\[
 b_n=\left[\int r_n(\omega)^2\,\dd\mu(\omega)\right]^{1/2},
 \qquad P_n(\omega)=\frac{r_n(\omega)}{b_n}\quad (b_n>0).
\]
The recursion ends if $b_n=0$. For the even measures considered here,
$a_n=0$ and the first step gives $r_1(\omega)=\omega$,
$b_1^2=\int\omega^2\,\dd\mu(\omega)$ and $P_1(\omega)=\omega/b_1$.

All integrals are finite sums over the retained transitions.
We store each value $P_n(\omega_{ij})$ multiplied by the square
root of the corresponding weight in Eq.~\eqref{eq:spectral-measure}.
The projections then reduce to ordinary dot products. For $F_0$
we also combine opposite frequencies by symmetry.

The main numerical advantage is that we avoid the increasingly
ill-conditioned moment matrices of Ref.~\cite[Eqs.~(2.19) and~(4.4)]{DuHuang2023}.
Liu and Narayan~\cite[Secs.~2.2 and~2.6]{LiuNarayan2021} discuss
this loss of accuracy and the use of stabilized Lanczos recursion
for discrete measures.
To test the effect in our calculation, we take $F_0$ with $O=x$ and $\beta=4$, retaining all
$N=250$ levels. For this fixed spectrum, double-precision spectral
Lanczos agrees with the determinant formula evaluated at 80-digit
precision to within $10^{-14}$ in relative error through $b_{60}$.
Rounding just the moments to double precision before the same
80-digit determinant calculation changes $b_{54}$ by $59\%$ and
gives $b_{55}^2<0$. This test isolates roundoff in the extraction
of the coefficients. We check the accuracy of the spectral data
separately.

We tested oscillator dimensions $N=150,200,250,350,500,750,1000$
for $F_0$ and $N=150,200,250,400,600,900,1200$ for $\mathbb P^2$.
The eigensystems and operator transformations were computed with
70--110 decimal-digit working precision for $F_0$ and 80 digits
for the main $\mathbb P^2$ runs. Independent mpmath and Wolfram
implementations agree for the exported $F_0$ data at $N=250$.
For $\mathbb P^2$, 40- and 80-digit calculations at $N=250$ give
the same exported recurrence coefficients. An independent
80-digit Lanczos recurrence agrees with the floating-point,
fully reorthogonalized recurrence to about $2.4\times10^{-14}$
in the tested cases through $b_{60}$. We also checked
$\mathbb P^2$ in the original, unbalanced oscillator basis.

Ritz states near the upper end of a finite oscillator basis
are particularly sensitive to basis truncation and can affect
higher Lanczos coefficients. To separate this effect from
finite arithmetic precision, we retain only levels
with $E_j<E_{\rm cut}$ and vary both $N$ and $E_{\rm cut}$.
Our reference calculations and comparisons are
\begin{equation}\label{eq:f0-checks}
 \begin{aligned}
 F_0:\quad &(N,E_{\rm cut})_{\rm ref}=(1000,26),\\
 &\text{comparison points: }(750,26),\ (1000,24),\ (1000,28).
 \end{aligned}
\end{equation}
\begin{equation}\label{eq:p2-checks}
 \begin{aligned}
 \mathbb P^2:\quad &(N,E_{\rm cut})_{\rm ref}=(1200,24),\\
 &\text{comparison points: }(900,24),\ (1200,20),\ (1200,28).
 \end{aligned}
\end{equation}
Each coefficient displayed below changes by less than $10^{-3}$
relative to its reference value in all three comparisons for
the corresponding model. A plotted sequence stops at its first
failure of this criterion. The accepted consecutive ranges are
listed in Table~\ref{tab:prefixes}. The tests measure sensitivity to the specified changes of basis and cutoff.
They do not bound the error in the infinite-dimensional limit.

\begin{table}[tb]
\centering
\begin{tabular}{llrrrr}
\hline
Model & Seed & $\beta=1$ & $\beta=2$ & $\beta=3$ & $\beta=4$\\
\hline
$\mathbb P^1\times\mathbb P^1$ & $e^x$ & -- & -- & 40 & 46\\
 & $x$ & 46 & 53 & 57 & 60\\
$\mathbb P^2$ & $e^x$ & -- & -- & 31 & 37\\
 & $x$ & 32 & 43 & 47 & 50\\
\hline
\end{tabular}
\caption{Largest $n$ in each consecutive sequence satisfying all
the $0.1\%$ stability checks. A dash denotes the divergent
infinite-dimensional norm of $e^x$ at $\beta\leq2$. The value 60
is also the largest recursion order tested.}
\label{tab:prefixes}
\end{table}

\subsection{The local \texorpdfstring{$\mathbb P^1\times\mathbb P^1$}{P1 x P1} model}
\label{subsec:f0-results}

\begin{figure}[!htb]
\centering
\includegraphics[width=\textwidth]{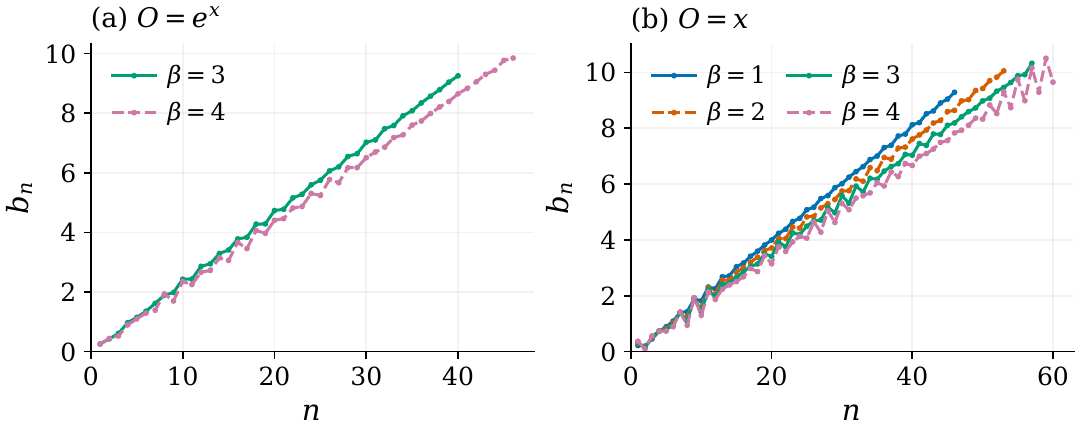}
\caption{Lanczos coefficients for the local
$\mathbb P^1\times\mathbb P^1$ model at $\hbar=1$:
(a) normalized seed proportional to $e^x$, at $\beta=3,4$;
(b) normalized seed proportional to $x$, at $\beta=1,2,3,4$.
The reference calculation uses $N=1000$ and $E_{\rm cut}=26$.
The curves end at $n=40,46$ in (a) and $n=46,53,57,60$ in (b),
respectively; every displayed coefficient passes the separate
basis and energy-cutoff stability checks.}
\label{fig:f0}
\end{figure}

Figure~\ref{fig:f0}(a) shows the corrected $e^x$ coefficients
at $\beta=3,4$. Beyond the first few coefficients, both sequences
have an approximately linear envelope over the displayed range,
with smaller oscillations superimposed. For example,
\begin{equation}\label{eq:f0-expx-values}
 \begin{array}{c|rrr}
 &b_{20}&b_{30}&b_{40}\\ \hline
 \beta=3&4.734&7.025&9.253\\
 \beta=4&4.406&6.508&8.650
 \end{array}
\end{equation}
The previous $N=250$ curves give approximately $b_{30}=9.3$
and $9.6$, respectively, as read from the published figure
\cite{DuHuang2023}. The discrepancy is much larger than the
changes in the present convergence tests.

The results for $O=x$ at all four inverse temperatures are
shown in Figure~\ref{fig:f0}(b). Their oscillations are more
pronounced, particularly at the larger inverse temperatures.
They also differ substantially from the earlier curves.
At $\beta=4$, for instance, we obtain $b_{30}=5.311$ and
$b_{40}=6.670$. The energy cutoff has a substantial effect on the sequence:
for $O=x$, $\beta=1$, the full $N=750$ sum gives
$b_{10}=5.260$, whereas the energy-cutoff controlled result
is $b_{10}=1.816$. The difference illustrates the sensitivity to the high-energy states in the finite basis.

\subsection{The local \texorpdfstring{$\mathbb P^2$}{P2} model}
\label{subsec:p2-results}

\begin{figure}[!htb]
\centering
\includegraphics[width=\textwidth]{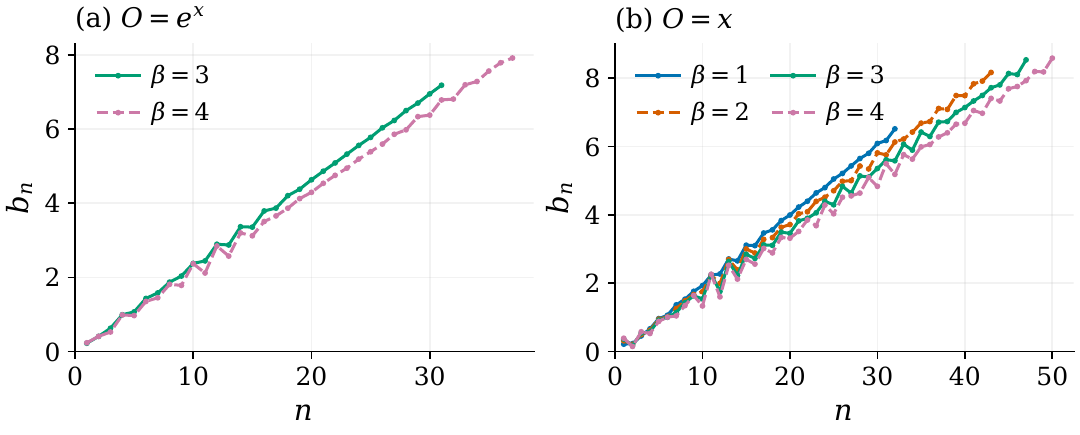}
\caption{Lanczos coefficients for the local $\mathbb P^2$ model
at $\hbar=1$: (a) normalized seed proportional to $e^x$,
at $\beta=3,4$; (b) normalized seed proportional to $x$,
at $\beta=1,2,3,4$. The reference calculation uses $N=1200$
and $E_{\rm cut}=24$. The accepted consecutive sequences end
at $n=31,37$ in (a) and $n=32,43,47,50$ in (b), respectively.}
\label{fig:p2}
\end{figure}

Figure~\ref{fig:p2}(a) shows the corrected $e^x$ sequences.
Their approximately linear growth over $10\leq n\leq30$
is similar to that of the $F_0$ model. Representative values are
\begin{equation}\label{eq:p2-expx-values}
 \begin{array}{c|rr}
 &b_{20}&b_{30}\\ \hline
 \beta=3&4.634&6.950\\
 \beta=4&4.296&6.378
 \end{array}
\end{equation}
The corresponding published $N=250$ values of $b_{30}$ are
approximately $11.4$ and $11.5$ \cite{DuHuang2023}.
The present tests support consecutive sequences only through
$n=31$ and $37$, respectively. 

For $O=x$, Figure~\ref{fig:p2}(b) displays the four temperatures.
At $\beta=4$ we find $b_{30}=4.836$ and $b_{40}=6.683$.
An independent calculation in the standard oscillator basis
at $N=250$, retaining all levels, gives $b_{10}=5.074$
for $O=x$, $\beta=3$, compared with the controlled result
$b_{10}=1.543$. Thus the discrepancy is already substantial
at relatively low recursion order.

In both models the envelope for $e^x$ is close to linear over the
resolved range, while the oscillations are larger for $x$.
The available range is too short to infer an asymptotic growth law.

\section{The quartic oscillator at positive coupling}\label{sec:quartic}

\subsection{Numerical results}\label{subsec:quartic-numerics}

The finite-temperature evolution of the position operator in the quartic oscillator was studied in Section~5 of Ref.~\cite{DuHuang2023}. We recompute its Lanczos coefficients here to examine the contribution of high-frequency transitions to the spectral recurrence. The Hamiltonian and normalized initial operator are
\begin{equation}\label{eq:quartic-H}
H_g=p^2+x^2+gx^4,\quad [x,p]=i,\quad g>0,\quad \mathcal O_0=\frac{x}{\|x\|_\beta},
\end{equation}
Since $H_g\geq x^2$, the Wightman norm of $x$ is bounded in terms of the thermal expectation value of the Hamiltonian and is finite at every $\beta>0$. Unlike the exponential initial operators in Section~\ref{sec:cy}, the position operator therefore imposes no further restriction on the inverse temperature. For comparison with the first panel of Fig.~5 of Ref.~\cite{DuHuang2023}, we use the same coupling and inverse temperatures,
\begin{equation}\label{eq:quartic-set-a}
g=\frac1{50},\qquad \beta=\frac12,\ \frac14,\ \frac18.
\end{equation}

We use the first $N$ harmonic-oscillator states with
$x=(a+a^\dagger)/\sqrt{2\Omega}$ and
$p=i\sqrt{\Omega/2}\,(a^\dagger-a)$. To construct the Hamiltonian matrix, we evaluate the matrix elements of $x^4$ in the full oscillator basis before projecting onto the finite-dimensional space. This retains contributions from intermediate states outside the truncated basis, which would be lost if we simply took the fourth power of the truncated position matrix.

After diagonalizing the Hamiltonian, we calculate the matrix elements $x_{ij}$ in the energy eigenbasis and construct the thermal spectral measure according to Eq.~\eqref{eq:spectral-measure}. Since $x$ is odd under parity, its nonzero matrix elements connect states of opposite parity. Hermiticity of $x$ also ensures that transitions of opposite frequency have equal spectral weights. The resulting measure is symmetric about $\omega=0$, so all diagonal Lanczos coefficients $a_n$ vanish.

For high-frequency transitions, the Boltzmann factor and small transition amplitudes can make the unnormalized weights too small to represent in ordinary floating-point arithmetic. To avoid underflow, we first compute the logarithm of each nonzero weight,
\[
 -\frac{\beta}{2}(E_i+E_j)+2\log|x_{ij}|.
\]
We can shift all these logarithms by the same constant before exponentiating because the common factor cancels on normalization. With the measure thus constructed, we use the Lanczos algorithm described in Section~\ref{subsec:method}, performing two passes of full reorthogonalization at each step to reduce the accumulation of roundoff errors.

\begin{figure}[tbp]\centering
\includegraphics[width=0.86\textwidth]{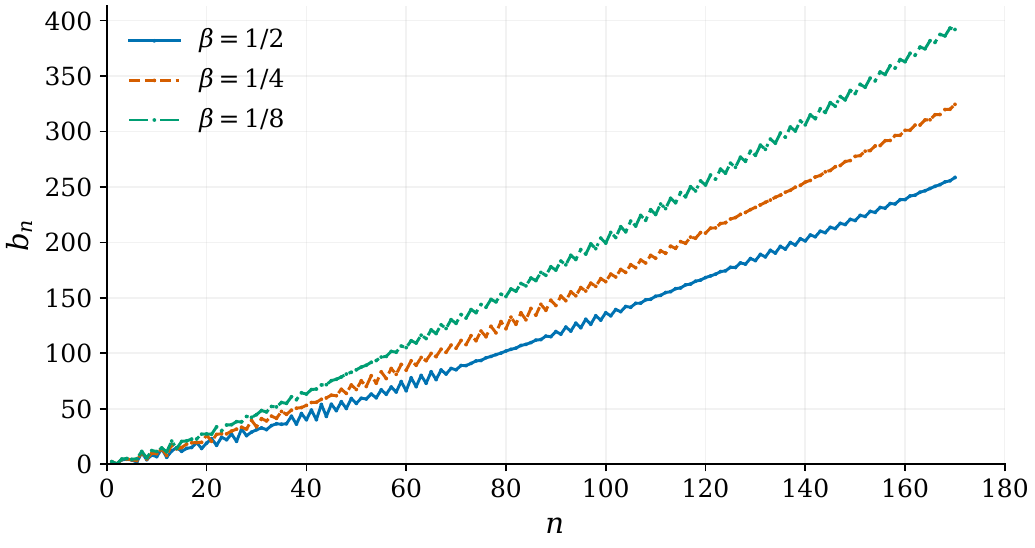}
\caption{Corrected Lanczos coefficients for the position operator in the positive-coupling quartic oscillator. The parameters $g=1/50$, $\hbar=1$, $\beta=1/2,1/4,1/8$ and the range $1\le n\le170$ match the first panel of Fig.~5 in Ref.~\cite{DuHuang2023}. All plotted coefficients pass the basis- and energy-cutoff stability tests.}\label{fig:quartic-corrected}
\end{figure}

High-energy eigenstates obtained in a finite oscillator basis are generally more sensitive to truncation than low-energy states. We therefore retain only states with energies below $E_{\rm cut}$ in the spectral measure and test the stability of the results by varying the basis dimension and energy cutoff separately. Our reference calculation uses $N=900$, $\Omega=3$ and $E_{\rm cut}=2000$, with 200 decimal digits for the eigensystem. We reduce the basis dimension to $N=750$ at the same cutoff and, in a separate set of tests, use $E_{\rm cut}=1800,2200,2400$ at $N=900$. All coefficients shown in Fig.~\ref{fig:quartic-corrected} ($1\leq n\leq170$) satisfy the $0.1\%$ stability criterion of Section~\ref{subsec:method}, with a maximum relative change below $5\times10^{-6}$.

We carry out two additional precision tests to distinguish arithmetic errors in the eigensystem from those in the Lanczos recurrence. First, increasing the spectral working precision from 100 to 160 decimal digits at $N=300$ changes each of the first 180 coefficients by less than $7\times10^{-13}$. Next, using the same eigenvalues and eigenvectors at $N=750$ and $E_{\rm cut}=2000$, we perform an independent 160-digit spectral recurrence and compare it with double-precision full reorthogonalization. At each of the three inverse temperatures in Eq.~\eqref{eq:quartic-set-a}, the differences between the first 180 coefficients are below $6\times10^{-13}$.

Figure~\ref{fig:quartic-corrected} shows the corrected coefficients. At $n=40$ we obtain
\begin{equation}\label{eq:quartic-b40}
b_{40}=40.0674,\quad 53.0263,\quad 63.2078
\qquad (\beta=\tfrac12,\tfrac14,\tfrac18).
\end{equation}
The corrected curves bend and oscillate, rather than following a single straight line. At the three temperatures the coefficients grow more rapidly over the resolved range as $\beta$ decreases, while the high plateau near $b_n\simeq900$ in the earlier plot disappears. As in Section~\ref{sec:cy}, the energy-cutoff test is particularly important because inaccurate high-energy states contribute to the high moments of the spectral measure.

What happens to these curves as the coupling is reduced towards zero?
The harmonic oscillator has just one pair of transition frequencies,
and its position chain ends at $b_2=0$. To see how the rest of the
chain emerges, we now take $g\to0^+$ at fixed index. The resulting
expansion has a limited range of validity even for small $g$.
In particular, it cannot describe the full $g=1/50$ curves in
Fig.~\ref{fig:quartic-corrected}.

\FloatBarrier

\subsection{Weak-coupling expansion and seed polynomials}\label{sec:quartic-weak-coupling}

For $g>0$ the position chain has a simple structure near the harmonic
limit. At fixed Lanczos index $n\geq1$ and inverse temperature
$0<\beta<\infty$, define
\begin{equation}\label{qa:order-of-limits}
\bar b_n=\lim_{g\to0^+}b_n(g,\beta).
\end{equation}
The first three blocks are shown below. Each dot is a Krylov basis
operator. As in the spin chain of Ref.~\cite{Loizeau:2026wvf},
$b_2$ vanishes linearly with the perturbation. Here the same scaling
recurs at $b_6,b_{12},\ldots$, as indicated by the dashed links.
The numbers above the solid lines give the limiting Lanczos
coefficients within the first two blocks.
\begin{center}
\begin{tikzpicture}[x=0.98cm,y=1cm,font=\small]
 \foreach \x/\y/\m in {0/1/2,2.6/5.6/4,7.2/12.2/6}{
   \draw[thick] (\x,0)--(\y,0);
   \draw[thin,black!55] (\x,-.19)--(\x,-.26)--(\y,-.26)--(\y,-.19);
   \node[below] at ({(\x+\y)/2},-.26) {\m\ sites};
 }
 \foreach \x/\n in {1/2,5.6/6,12.2/12}{
   \draw[dashed,thick,black!65] (\x,0)--++(1.6,0)
     node[midway,above=2pt] {$b_{\n}$};
 }
 \foreach \x in {0,1,2.6,3.6,4.6,5.6,7.2,8.2,9.2,10.2,11.2,12.2,13.8}
   \fill (\x,0) circle (2.35pt);
 \foreach \x/\val in {0.5/2,3.1/2\sqrt{3},4.1/4,5.1/2\sqrt{3}}
   \node[above=2pt] at (\x,0) {$\val$};
 \node[right] at (13.8,0) {$\cdots$};
\end{tikzpicture}
\end{center}
Each block adds one pair of harmonics to those of the preceding block.
This accounts for the successive lengths $2,4,6,\ldots$. The common
thermal factor in the weights cancels within a block but survives in
the link to the next block. We derive both features below.

At $g=0$, the Liouvillian $\mathcal L_g=[H_g,\cdot]$ satisfies $\mathcal L_0x=-2ip$ and $\mathcal L_0^2x=4x$. The position operator connects adjacent harmonic-oscillator levels, and its thermal spectrum is supported on the two frequencies $\pm2$. Thus $b_1=2$, $b_2=0$, and the Krylov space is spanned by $x$ and $p$. The quartic interaction gives
\[
 \mathcal L_g^2x=4x+8gx^3.
\]
Since $x^3$ does not belong to the space spanned by $x$ and $p$, projection onto the orthogonal complement of this space produces a new operator direction. The norm of the residual vanishes linearly with $g$, whereas the normalized vector has a nonzero limit as $g\to0^+$. Higher-degree polynomials appear at subsequent steps. Thus the normalized directions generated at nonzero coupling can survive in the weak-coupling limit, while the recursion at strictly zero coupling terminates at the second coefficient.

The origin of these directions can also be seen in the energy basis. Parity restricts the transitions of $x$ to odd level separations. Label the eigenstates by their harmonic-oscillator indices and let $q=2r+1$, with $m,r\geq0$ fixed. First-order energy perturbation theory and the leading transition amplitudes (derived in Appendix~\ref{app:quantum-transitions}; see also Ref.~\cite{JaeckelSchenk2018}) give
\begin{equation}\label{qa:level-splitting}
E_{m+2r+1}-E_m=4r+2+3g(2r+1)(m+r+1)+O(g^2).
\end{equation}
\begin{equation}\label{qa:transition}
\langle m+2r+1|x|m\rangle=\frac{g^r}{\sqrt2\,8^r}\sqrt{\frac{(m+2r+1)!}{m!}}+O(g^{r+1}).
\end{equation}
At a given $r$, the gaps approach a common value $4r+2$ as $g\to0^+$, but their first-order shifts depend on the initial level $m$, producing a splitting of order $g$. For $r\geq1$, the transitions are absent in the harmonic limit and their leading matrix elements are proportional to $g^r$. In constructing new Krylov directions, we must therefore account for both the shifts of the lower harmonics and the spectral weights of higher harmonics appearing at successive perturbative orders.

To see how to separate these contributions, consider a polynomial
$P$ of the Liouvillian $\mathcal L_g$. In the energy
basis it acts on each transition by multiplication,
\begin{equation}\label{qa:transition-polynomial}
 \langle m+q|P(\mathcal L_g)x|m\rangle
 =P(E_{m+q}-E_m)\langle m+q|x|m\rangle .
\end{equation}
For $r<k$, a zero of multiplicity $k-r$ at the harmonic frequency $2q=4r+2$
supplies $k-r$ powers of $g$ from the splitting in
Eq.~\eqref{qa:level-splitting}. Together with the $g^r$ in
Eq.~\eqref{qa:transition}, this brings the transition to order
$g^k$. We will use such zeros at both signs of each lower frequency
to construct the first operator in block $k$.

We use perturbation theory at fixed order~\cite{BenderWu1969}.
For the leading terms below it suffices that the thermal inner
products of fixed polynomials differ from their harmonic values by
$O(g)$. To see this, write each imaginary-time kernel in the
Wightman product as a harmonic kernel times the harmonic path average
of $\exp[-g\int x(\tau)^4\,\dd\tau]$ at fixed endpoints.
For $g\geq0$ the change in this factor is bounded by $g$ times the
average of $\int x(\tau)^4\,\dd\tau$. The harmonic paths are Gaussian
with a mean linear in the endpoints. The bound is thus $g$ times
a polynomial in the endpoints, integrable against the harmonic
kernels. Momentum insertions require only a fixed number of endpoint
derivatives and give the same order in $g$. The estimate depends on the polynomial degree and on
$\beta$.

We use Weyl symbols to keep track of the order of $x$ and $p$
in repeated commutators with $H_g$. In this representation a
symmetrically ordered operator corresponds to a polynomial in
commuting variables $x,p$ (see also Ref.~\cite{Pal:2026otf}).
As shown in Appendix~\ref{app:weyl}, the Liouvillian acts on
these polynomials as
\begin{equation}\label{qa:weyl-L}
\mathcal L_g f=2i(x\partial_p-p\partial_x)f+ig(4x^3\partial_p-x\partial_p^3)f.
\end{equation}
The harmonic term $\mathcal L_0$ preserves polynomial degree. The two
terms proportional to $g$ raise and lower the degree by two,
respectively. At order $g^j$, a power of $\mathcal L_g$ acting on
$x$ therefore produces an odd polynomial of degree at most $2j+1$.

For example, $(\mathcal L_g^2-4)x=8gx^3$ removes the zeroth-order
term. To obtain the next Krylov direction, we still have to project
out the components of $x^3$ along $x$ and $p$. We follow the same
two steps at arbitrary order. First we construct a monic polynomial
$P_k$ for which $P_k(\mathcal L_g)x$ starts at order $g^k$.
We then remove all earlier directions by thermal orthogonal projection.

To identify the frequencies at each degree, set $z=x+ip$ and
$\bar z=x-ip$. The harmonic Liouvillian acts diagonally,
\begin{equation}
 \mathcal L_0(z^a\bar z^b)=2(b-a)z^a\bar z^b.
\end{equation}
At degree $2j+1$ the possible frequencies are
$\pm2,\pm6,\ldots,\pm(4j+2)$. The pair $\pm(4\ell+2)$ first
appears at order $g^\ell$ or higher. Equation~\eqref{qa:transition-polynomial}
then suggests the monic polynomial
\begin{equation}\label{qa:Pk}
P_k(\zeta)=\prod_{\ell=0}^{k-1}[\zeta^2-(4\ell+2)^2]^{k-\ell},
\qquad \deg P_k=N_k=k(k+1).
\end{equation}
The zeros cancel all contributions below order $g^k$, so
\begin{equation}\label{qa:cancellation}
P_k(\mathcal L_g)x=O(g^k).
\end{equation}
Appendix~\ref{app:seed-resolvent} derives this cancellation for each
coefficient of the phase-space polynomial. For example,
$P_1(\zeta)=\zeta^2-4$ and $P_2(\zeta)=(\zeta^2-4)^2(\zeta^2-36)$.
The double zeros at $\pm2$ also cancel the first-order shift of
the fundamental frequency. Write
\[
 P_k(\mathcal L_g)x=g^kU_k+O(g^{k+1}),
\]
and denote by $S_k$ the homogeneous part of $U_k$ of degree $2k+1$. The lower-degree components lie in the polynomial space generated by the previous Krylov blocks, as established in Section~\ref{sec:blocks}. Direct calculation (Appendix~\ref{app:seed-resolvent}) gives
\begin{equation}\label{qa:seed-examples}
S_0=x,\qquad S_1=8x^3,\qquad S_2=4608x^3(x^2-7p^2).
\end{equation}
Already at $k=2$ the new direction depends on both $x$ and $p$.
The quantum third derivative in Eq.~\eqref{qa:weyl-L} also produces
a term $2304x$ in $U_2$, which lies in the first block.

The highest degree $2k+1$ at order $g^k$ can be reached only if
each insertion of the interaction raises the degree by two. We can
therefore omit the third derivative in Eq.~\eqref{qa:weyl-L} when
computing $S_k$. What remains is the classical Liouvillian
$\mathcal L_{\rm cl}=i\{h_g,\cdot\}$, where $h_g=p^2+x^2+gx^4$.
The projection and norms still require the quantum Wightman inner product.

In action-angle variables $(I,\theta)$, the classical Liouvillian
is $-i\Omega(I)\partial_\theta$. Write the position along a periodic
orbit as $x=\sum_q a_q(I)e^{iq\theta}$. The symmetry
$x(\theta+\pi)=-x(\theta)$ allows only odd harmonics. Choosing
$\theta=0$ at the right turning point gives $a_{-q}=a_q$.
Appendix~\ref{app:classical-harmonics} gives
\[
 \Omega(I)=2+3gI+O(g^2),\qquad
 a_{2r+1}=\frac{g^r I^{r+1/2}}{\sqrt2\,8^r}+O(g^{r+1}).
\]
For $q=2r+1$, the polynomial $P_k(\mathcal L_{\rm cl})$ multiplies
the harmonic by $P_k(q\Omega)$. When $r<k$, the factor
$q^2\Omega^2-4q^2=12q^2gI+O(g^2)$ occurs $k-r$ times.
When $r=k$, the amplitude itself is of order $g^k$.
All $k+1$ pairs thus contribute at the same order,
\[
 a_qP_k(q\Omega)=\frac{g^k I^{k+1/2}}{\sqrt2}A_{k,r}+O(g^{k+1}),
\]
where, for $0\leq r\leq k$,
\begin{equation}\label{qa:A}
 A_{k,r}=\frac{(12q^2)^{k-r}}{8^r}
 \prod_{\substack{0\leq\ell<k\\\ell\neq r}}
 [4q^2-(4\ell+2)^2]^{k-\ell},\qquad q=2r+1.
\end{equation}
An empty product equals one. To extract the coefficient of $g^k$,
we can now use the harmonic action $I_0=(x^2+p^2)/2$ and angle
$\theta_0$, with $z=\sqrt{2I_0}e^{-i\theta_0}$. This gives
\begin{equation}\label{qa:seed-Fourier}
 S_k=2^{-k-1}\sum_{r=0}^k A_{k,r}
 \bigl[z^{k+r+1}\bar z^{k-r}+\bar z^{k+r+1}z^{k-r}\bigr].
\end{equation}
Each pair of monomials has frequencies $\pm(4r+2)$. The products
are ordinary products of Weyl symbols. For example,
$A_{1,0}=12$ and $A_{1,1}=(36-4)/8=4$ give
\[
 S_1=\tfrac14\bigl[12(z^2\bar z+\bar z^2z)+4(z^3+\bar z^3)\bigr]=8x^3.
\]
For $k=2$ the three amplitudes are
$(A_{2,0},A_{2,1},A_{2,2})=4608(-1,3,2)$. Substitution in
Eq.~\eqref{qa:seed-Fourier} recovers $S_2$ in
Eq.~\eqref{qa:seed-examples}. We next use these amplitudes to
compute the thermal spectral weights.
\subsection{Block structure and intra-block coefficients}\label{sec:blocks}

The harmonic decomposition in Eq.~\eqref{qa:seed-Fourier} has a nonzero amplitude at every one of its frequencies. Repeated application of $\mathcal L_0$ to $S_j$ can therefore separate the individual harmonics. Let $\mathscr H_d$ be the space of homogeneous Weyl polynomials of degree $d$, and denote the $2j+2$ frequencies in $S_j$ by $\xi_i$ and the corresponding eigenmonomials by $e_i$. Then
\[
 S_j=\sum_i c_i e_i,\qquad \mathcal L_0^mS_j=\sum_i c_i\xi_i^m e_i,
 \qquad c_i\ne0.
\]
A linear dependence among $S_j,\mathcal L_0S_j,\ldots,\mathcal L_0^{2j+1}S_j$ would give coefficients $d_m$, not all zero, such that $\sum_{m=0}^{2j+1}d_m\xi_i^m=0$ for every $i$. But a nonzero polynomial of degree at most $2j+1$ cannot have $2j+2$ distinct roots. The vectors are thus independent, and their number equals the dimension of $\mathscr H_{2j+1}$.

These homogeneous polynomial directions carry different powers of the coupling in the original Krylov sequence $x,\mathcal L_g x,\ldots$. To retain them in the limit, we use Eq.~\eqref{qa:cancellation} to cancel the lower perturbative orders and divide the resulting vectors by the corresponding power of the coupling. The degrees $N_j=j(j+1)$ of $P_j$ are separated by $N_{j+1}-N_j=2j+2$, which is precisely the dimension of $\mathscr H_{2j+1}$. We accordingly recombine the first $N_k$ Krylov vectors as
\begin{equation}\label{qa:triangular-basis}
T_{j,m}(g)=g^{-j}P_j(\mathcal L_g)\mathcal L_g^m x,\qquad 0\leq j<k,\qquad 0\leq m\leq2j+1.
\end{equation}
The vectors are ordered by increasing $j$ and, within each group, by increasing $m$. Since $P_j$ is monic, each $T_{j,m}$ is a linear combination of $g^{-j}\mathcal L_g^{N_j+m}x$ and earlier Krylov vectors. At $g\ne0$ this transformation is invertible and preserves the Krylov subspace at every step.

As $g\to0^+$, $T_{j,m}$ tends to $\mathcal L_0^mU_j$, whose highest-degree part is $\mathcal L_0^mS_j$. We have already established independence of the highest-degree parts within each group, while different groups have different highest degrees. Comparing terms in descending order of degree thus establishes independence of all the limiting vectors. Their number, $\sum_{j=0}^{k-1}(2j+2)=N_k$, equals the dimension of the odd polynomial space of degree at most $2k-1$. The limiting vectors therefore span
\[
 \mathscr F_{2k-1}=\mathscr H_1\oplus\mathscr H_3\oplus\cdots\oplus\mathscr H_{2k-1}.
\]

To construct the normalized Krylov operator at step $n$, we subtract from $\mathcal L_g^n x$ its projection onto the span of the first $n$ Krylov vectors. Denote the thermal orthogonal projection by $\Pi_n$ and the residual by
\[
 V_n=(1-\Pi_n)\mathcal L_g^n x.
\]
For $n=N_j+m$, the monic form of $P_j$ ensures that $V_n=g^j(1-\Pi_n)T_{j,m}$. By the independence established above, the vectors $T_{j,m}$ have a nondegenerate limiting Gram matrix, so their orthogonal residuals have strictly positive limiting norms. Using the thermal expansion of Section~\ref{sec:quartic-weak-coupling}, we obtain
\begin{equation}
\|V_{N_j+m}\|_\beta=g^j\bigl(d_{j,m}+O(g)\bigr),\qquad 0\leq m\leq2j+1,
\end{equation}
where $d_{j,m}>0$ is independent of $g$.

To extract $b_n$, write $\mathcal O_{n-1}=V_{n-1}/\|V_{n-1}\|_\beta$.
The difference between $V_{n-1}$ and $\mathcal L_g^{n-1}x$ lies in
the span of the first $n-1$ Krylov vectors. Applying $\mathcal L_g$
maps that difference into the span of the first $n$ vectors, so
$(1-\Pi_n)\mathcal L_g V_{n-1}=V_n$. In the Lanczos recurrence
\begin{equation}
 \mathcal L_g\mathcal O_{n-1}
 =b_{n-1}\mathcal O_{n-2}+b_n\mathcal O_n,
\end{equation}
the diagonal coefficient vanishes by symmetry of the position
spectrum. Applying $1-\Pi_n$ leaves only $b_n\mathcal O_n$, giving
\begin{equation}
 b_n=\frac{\|V_n\|_\beta}{\|V_{n-1}\|_\beta}.
\end{equation}
For each internal coefficient $b_{N_j+m}$ with $1\leq m\leq2j+1$,
the common factor $g^j$ cancels between the norms, leaving the
nonzero limit $d_{j,m}/d_{j,m-1}$. At the start of a new
block the numerator gains one power of $g$. Thus block $k$ contains
the $2k+2$ sites $N_k\leq n<N_{k+1}$, and the coefficients
$b_{N_k}$ at $N_k=2,6,12,20,\ldots$ vanish linearly with $g$.
In the limit the tridiagonal Lanczos matrix separates into
independent finite blocks.
The first vector in block $k$ comes from $U_k$, but its components of degree below $2k+1$ are already contained in the preceding blocks. Since $U_k-S_k\in\mathscr F_{2k-1}$, it suffices to subtract from $S_k$ its thermal orthogonal projection onto $\mathscr F_{2k-1}$ and normalize the result. Although $S_k$ is homogeneous, the projected polynomial generally also contains lower-degree terms.

The Gaussian thermal correlations of the harmonic oscillator allow us to perform this projection by Wick ordering. Here the contractions are determined by the finite-temperature correlators rather than by the vacuum. We denote the two-point contraction within a Weyl polynomial by $v=\langle x^2\rangle_\beta=\langle p^2\rangle_\beta$. When taking the Wightman inner product of two polynomials, the contraction between factors on opposite sides of the inner product is $c=(x|x)_\beta=(p|p)_\beta$. For $H_0=2a^\dagger a+1$ the thermal occupation number is $(e^{2\beta}-1)^{-1}$, giving (see Appendix~\ref{app:wick})
\begin{equation}\label{qa:covariances}
v=\tfrac12\coth\beta,\qquad c=\tfrac12\operatorname{csch}\beta.
\end{equation}
For the cubic operator, the relations $(x|x^3)_\beta=3vc$ and $(x|x)_\beta=c$ show that subtracting $3vx$ from $x^3$ removes its component along $x$. The resulting polynomial $:x^3:_v=x^3-3vx$ is also orthogonal to $p$. More generally, Wick polynomials defined with internal contraction $v$ are mutually orthogonal at different total degrees; only the cross contraction $c$ remains when evaluating their Wightman inner products. The norm in the complex basis is (Appendix~\ref{app:wick})
\begin{equation}\label{qa:Wick-norm}
\bigl\|:z^a\bar z^b:_v\bigr\|_\beta^2=a!b!(2c)^{a+b}.
\end{equation}
The first vector of block $k$, before normalization, is therefore the Wick polynomial $:S_k:_v$. In terms of the harmonic thermal projection $\Pi_{N_k}^{(0)}$ onto $\mathscr F_{2k-1}$,
\[
 (1-\Pi_{N_k}^{(0)})U_k=(1-\Pi_{N_k}^{(0)})S_k=:S_k:_v.
\]
Wick ordering commutes with $\mathcal L_0$ because the harmonic thermal covariance is invariant under phase rotations,
\[
 \mathcal L_0:z^a\bar z^b:_v=2(b-a):z^a\bar z^b:_v.
\] The spectral weight of each component of Eq.~\eqref{qa:seed-Fourier} is its squared amplitude times the squared norm of Eq.~\eqref{qa:Wick-norm}. All components have total degree $2k+1$, so the common factor $2^{-2k-2}(2c)^{2k+1}$ cancels on normalization and only
\begin{equation}\label{qa:W}
W_{k,r}=A_{k,r}^2(k+r+1)!(k-r)!
\end{equation}
remains, with all $W_{k,r}>0$. The seed of block $k$ therefore has the finite symmetric spectral measure
\begin{equation}\label{qa:measure}
\dd\nu_k(\omega)=\sum_{r=0}^kW_{k,r}
 \bigl[\delta(\omega-(4r+2))+\delta(\omega+(4r+2))\bigr]\dd\omega.
\end{equation}
We omit the overall normalization because it cancels in the
Lanczos coefficients. Orthogonalizing $1,\omega,\omega^2,\ldots$
with respect to $\nu_k$ gives the Jacobi matrix of $\mathcal L_0$
in block $k$. Its $2k+2$ eigenvalues are the frequencies
$\{\pm2,\pm6,\ldots,\pm(4k+2)\}$, and its $2k+1$ internal
coefficients are all positive.

Although the initial Wick polynomial varies with temperature, the spectral weights of all harmonics in a given block share the same temperature factor. This factor cancels on normalization, leaving temperature-independent limiting intra-block coefficients. Using the fixed-order expansion of the residual norms, we can write
\begin{equation}\label{qa:internal}
b_{N_k+j}(g,\beta)=\bar b_{N_k+j}+O(g),\qquad 1\leq j\leq2k+1.
\end{equation}

The original Lanczos calculation, involving infinitely many energy levels, thus reduces in the weak-coupling limit to an orthogonal-polynomial problem with only $2k+2$ frequencies. A finite set of spectral moments determines each block exactly. Write $M_\ell^{(k)}=\int\omega^\ell\,\dd\nu_k$ for its moment of order $\ell$. The Gram matrix of $1,\omega,\ldots,\omega^{j-1}$ has entries $M_{a+b}^{(k)}$. Denote the determinant of this $j\times j$ Hankel matrix by $D_j^{(k)}$, so that
\begin{equation}\label{qa:finite-moments}
\begin{split}
M_\ell^{(k)}&=\sum_{r=0}^kW_{k,r}\bigl[(4r+2)^\ell+(-4r-2)^\ell\bigr],\\
D_j^{(k)}&=\det(M_{a+b}^{(k)})_{a,b=0}^{j-1},\qquad D_0^{(k)}=1.
\end{split}
\end{equation}
Monic orthogonalization gives $D_{j+1}^{(k)}=\prod_{i=0}^j h_i$, where $h_i$ is the squared norm of the monic polynomial of degree $i$. Thus $h_j=D_{j+1}^{(k)}/D_j^{(k)}$. Taking successive norm ratios gives
\begin{equation}\label{qa:internal-determinants}
\bar b_{N_k+j}^{\,2}=\frac{D_{j+1}^{(k)}D_{j-1}^{(k)}}{(D_j^{(k)})^2},\qquad 1\leq j\leq2k+1.
\end{equation}
At $k=1$ we have $A_{1,0}=12$ and $A_{1,1}=4$, hence $W_{1,0}=288$ and $W_{1,1}=96$, or relative weights $(3,1)$. For comparison across blocks, define the relative weight vector
\[
 \mathbf{W}^{\mathrm{rel}}_k=\frac{1}{W_{k,0}}(W_{k,0},\ldots,W_{k,k}),
\]
with components ordered by increasing frequency magnitude. The first four examples are
\begin{equation}\label{qa:weight-examples}
\begin{aligned}
\mathbf{W}^{\mathrm{rel}}_0&=(1),& \mathbf{W}^{\mathrm{rel}}_1&=(1,1/3),\\
\mathbf{W}^{\mathrm{rel}}_2&=(1,18,40),& \mathbf{W}^{\mathrm{rel}}_3&=(1,540,50000,1400000).
\end{aligned}
\end{equation}
For $k=1$, the equivalent weights $(3,1)$ give $M_0=8$, $M_2=96$ and $M_4=2688$. Equation~\eqref{qa:internal-determinants} yields the first two coefficients,
\[
 \bar b_3^2=\frac{M_2}{M_0}=12,\qquad
 \bar b_4^2=\frac{M_4}{M_2}-\frac{M_2}{M_0}=16.
\]
The eigenvalues of this block are $\pm2,\pm6$, so the trace of the squared Jacobi matrix immediately gives $\bar b_5^2=12$. Hence
\begin{equation}\label{qa:cubic-block}
(\bar b_3,\bar b_4,\bar b_5)=(2\sqrt3,4,2\sqrt3).
\end{equation}
For $k=2$ the weights $(1,18,40)$ in Eqs.~\eqref{qa:finite-moments} and~\eqref{qa:internal-determinants} give
\begin{equation}\label{qa:quintic-block}
(\bar b_7^2,\ldots,\bar b_{11}^2)=\left(\frac{4652}{59},\frac{834048}{68617},\frac{8616124}{210503},\frac{23818240}{6608129},\frac{162900}{36509}\right).
\end{equation}
The two nontrivial blocks in Eqs.~\eqref{qa:cubic-block} and~\eqref{qa:quintic-block} illustrate how the relative harmonic weights produce quite different coefficients even within a single block.

\subsection{Inter-block Lanczos coefficients}\label{sec:quartic-links}

The Lanczos coefficient $b_{N_k}$ connecting blocks $k-1$ and $k$ is determined by the ratio of the norms of the first residual in the latter block and the last residual in the former. Their leading terms belong to Wick spaces of degrees $2k+1$ and $2k-1$, respectively, and have different thermal norms. We must now retain the overall factors that canceled in the calculation of the intra-block coefficients.

From Eqs.~\eqref{qa:seed-Fourier} and~\eqref{qa:Wick-norm}, the unnormalized spectral measure of the initial direction $:S_j:_v$ in block $j$ is $\gamma_j\nu_j$, with
\[
 \gamma_j=2^{-2j-2}(2c)^{2j+1}.
\]
For the last residual of block $k-1$, let $h_{2k-1}^{(k-1)}$ denote the squared norm of the monic polynomial of degree $2k-1$ with respect to $\nu_{k-1}$. The ratio of residual norms then gives
\[
 b_{N_k}^2=g^2\frac{\gamma_k}{\gamma_{k-1}}\frac{2\sum_{r=0}^kW_{k,r}}{h_{2k-1}^{(k-1)}}+O(g^3).
\]
Since $\gamma_k/\gamma_{k-1}=c^2$, the ratio retains the temperature dependence of the thermal inner product. The remaining norm $h_{2k-1}^{(k-1)}$ can be evaluated by Lagrange interpolation at the $2k$ discrete frequencies of the preceding block (Appendix~\ref{app:links}). Substituting this result and using Eq.~\eqref{qa:covariances}, we obtain
\begin{equation}\label{qa:links}
\begin{split}
b_{N_k}(g,\beta)&=gC_k\operatorname{csch}\beta+O(g^2),\qquad k\geq1,\\
C_k^2&=9\left(\sum_{r=0}^kW_{k,r}\right)
\left(\sum_{r=0}^{k-1}\frac{(2r+1)^2(k+r+1)(k-r)}{W_{k,r}}\right).
\end{split}
\end{equation}
The coefficient $C_k$ depends only on the relative weights of the frequencies and is independent of temperature. For instance, substituting the weights $(3,1)$ for $k=1$ gives $C_1^2=24$, while the weights $(1,18,40)$ for $k=2$ yield $C_2^2=4248$. The first four values are
\begin{equation}\label{qa:C-examples}
C_1=2\sqrt6,\qquad C_2=6\sqrt{118},\qquad C_3\simeq1.26045\times10^4,\qquad C_4\simeq4.92735\times10^7.
\end{equation}
The first two Lanczos coefficients can also be obtained directly from the recurrence. The identity $\mathcal L_g^2x=4x+8gx^3$ gives
\[
 b_1^2=4+8g\frac{(x|x^3)_\beta}{(x|x)_\beta}.
\]
The ratio at $g=0$ is $3v$, so $b_1=2+6gv+O(g^2)$. The second residual is $8g:x^3:_v+O(g^2)$ for the unnormalized seed $x$, with $\|:x^3:_v\|^2=6c^3$ and $\|\mathcal L_0x\|^2=4c$, and the ratio of successive residual norms gives
\begin{equation}\label{qa:low-order}
b_1=2+3g\coth\beta+O(g^2),\qquad b_2=2\sqrt6\,g\operatorname{csch}\beta+O(g^2).
\end{equation}

\begin{figure}[!htbp]\centering
\includegraphics[width=\textwidth]{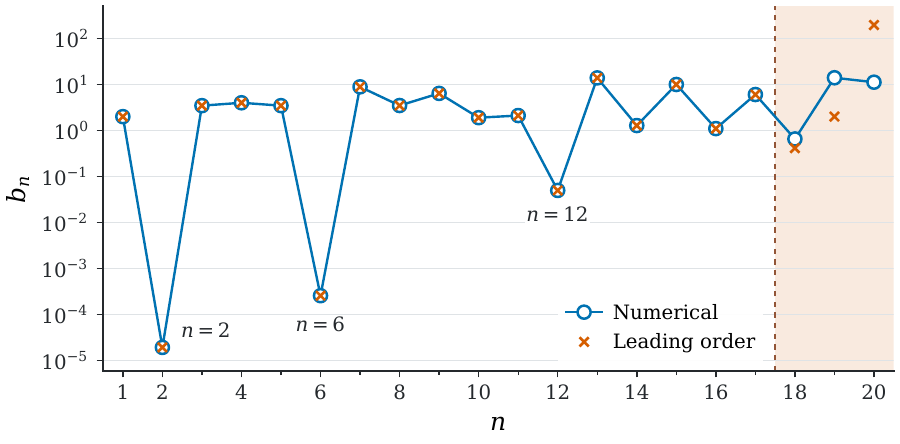}
\caption{Position chain at $g=10^{-6}$ and $\beta=1/4$.
Circles show the numerical coefficients and crosses the leading
values from Eqs.~\eqref{qa:internal-determinants} and~\eqref{qa:links}.
The logarithmic scale resolves the weak links at $n=2,6,12$.
The discrepancy is below $0.05\%$ of the leading value through
$n=17$ and exceeds $50\%$ at each shaded index, $n=18,19,20$.}
\label{fig:quartic-perturbative}
\end{figure}

To test the analytic block structure, we compute the Lanczos coefficients at $g=10^{-6}$ and $\beta=1/4$. Our reference calculation uses $N=300$, $\Omega=1$ and $E_{\rm cut}=350$, with 100 decimal digits for both the eigensystem and the spectral recurrence. We also test numerical stability by reducing the basis dimension to $N=200$ and by taking energy cutoffs of 250 and 300.
Across these tests all twenty coefficients in
Fig.~\ref{fig:quartic-perturbative} agree to at least twelve
significant figures.

The first three weak links in Fig.~\ref{fig:quartic-perturbative}
are easy to identify. At $n=2,6,12$ the numerical values are
$1.93926\times10^{-5}$, $2.58002\times10^{-4}$ and $0.0498975$,
respectively. Through $n=17$ every coefficient agrees with its
leading value to within $0.05\%$. The agreement breaks down at $n=18$,
inside the eight-site block. The prediction is $0.41397$ and the
numerical value is $0.65457$. For the next inter-block coefficient $b_{20}$,
the leading term has already reached $195.06$, whereas the numerical
coefficient is $11.20$.

\FloatBarrier

\subsection{Large indices and the order of limits}\label{sec:validity}

\paragraph*{The limiting sequence.}
We first take $g\to0^+$ at fixed $n$ as in Eq.~\eqref{qa:order-of-limits}
and only then let $n$ increase.

As $k$ increases, the weights in Eq.~\eqref{qa:weight-examples}
concentrate at the highest frequencies. For the two outermost
pairs, Appendix~\ref{app:weight-asymptotics} gives
\begin{equation}\label{qa:outer-ratio}
\rho_k:=\frac{W_{k,k-1}}{W_{k,k}}=\frac{36(2k-1)^2}{k^2(2k+1)\binom{2k}{k}^2}\sim72\pi\,16^{-k}.
\end{equation}
The total weight outside these two pairs is $O(k^{-4}W_{k,k-1})$.
Thus most of the weight lies at $\omega=\pm(4k+2)$, with the leading
correction from $\pm(4k-2)$.

The squared frequencies of these two pairs differ by
$(4k+2)^2-(4k-2)^2=32k$. Taking normalized averages with respect to
$\nu_k$ gives
\begin{equation}
 \begin{aligned}
 \langle\omega^2\rangle_{\nu_k}&=(4k+2)^2-32k\rho_k[1+o(1)],\\
 \operatorname{Var}_{\nu_k}(\omega^2)&=(32k)^2\rho_k[1+o(1)].
 \end{aligned}
\end{equation}
The remaining weights change the variance by a relative $O(k^{-2})$
at most. Since the measure is even, the first two nonconstant monic
orthogonal polynomials are $\omega$ and
$\omega^2-\langle\omega^2\rangle_{\nu_k}$. Their norms give
\[
 \bar b_{N_k+1}=\sqrt{\langle\omega^2\rangle_{\nu_k}},\qquad
 \bar b_{N_k+2}=\sqrt{\frac{\operatorname{Var}_{\nu_k}(\omega^2)}
                                {\langle\omega^2\rangle_{\nu_k}}}.
\]
Substituting the mean, variance and asymptotic form of $\rho_k$ gives
\begin{align}
\bar b_{k(k+1)+1}&=4k+2-(288\pi+o(1))16^{-k},\label{qa:first-large}\\
\bar b_{k(k+1)+2}&=(48\sqrt{2\pi}+o(1))4^{-k}.\label{qa:second-large}
\end{align}
These formulas compare the first and second coefficients of
successive blocks as $k$ increases. The outermost frequency pair
alone would give a two-site chain with $\bar b_{N_k+1}=4k+2$
and $\bar b_{N_k+2}=0$. The small weight at the next pair gives
$\omega^2$ a nonzero variance and makes the second coefficient
positive but exponentially small.

The operator norm of the block-$k$ Jacobi matrix is $4k+2$, so this
is an upper bound on every internal coefficient. Since $n=k^2+O(k)$
inside the block, the bound divided by $\sqrt n$ tends to 4.
Equation~\eqref{qa:first-large} gives a subsequence attaining this
limit, while the zeros between blocks give the lower limit. Thus
\begin{equation}\label{qa:limsup}
\limsup_{n\to\infty}\frac{\bar b_n}{\sqrt n}=4,\qquad
\liminf_{n\to\infty}\frac{\bar b_n}{\sqrt n}=0.
\end{equation}

\begin{figure}[!t]\centering
\includegraphics[width=\textwidth]{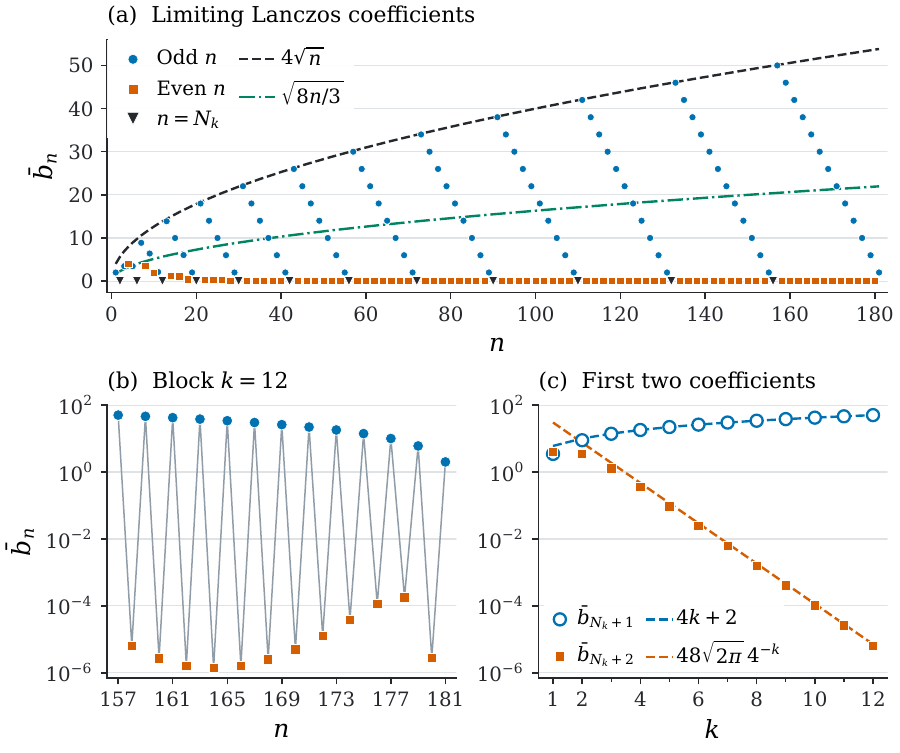}
\caption{Limiting Lanczos coefficients from Eq.~\eqref{qa:measure}.
(a) Circles and squares show the internal coefficients at odd and
even $n$, respectively. Triangles mark the zeros at $N_k=k(k+1)$.
The curves show the asymptotic upper envelope $4\sqrt n$ and block
root mean square $\sqrt{8n/3}$. (b) A logarithmic scale resolves
the alternating large and small coefficients in block $k=12$.
(c) The first and second coefficients of successive blocks, with
the leading terms of Eqs.~\eqref{qa:first-large}
and~\eqref{qa:second-large} shown as dashed lines.}
\label{fig:quartic-blocks}
\end{figure}

Although the individual coefficients differ greatly, their mean square within a block depends only on its spectrum. Let $J^{(k)}$ be the limiting Jacobi matrix of block $k$. Evaluating the trace of its square from the matrix entries and from the eigenvalues gives
\[
 \operatorname{Tr}[(J^{(k)})^2]
 =2\sum_{j=1}^{2k+1}\bar b_{N_k+j}^2
 =2\sum_{r=0}^k(4r+2)^2.
\]
Therefore
\begin{equation}\label{qa:rms}
\frac1{2k+1}\sum_{j=1}^{2k+1}\bar b_{N_k+j}^2=\frac{4(k+1)(2k+3)}3.
\end{equation}
Since $n=k^2+O(k)$ within block $k$, the root mean square is
asymptotic to $\sqrt{8n/3}$.

In Fig.~\ref{fig:quartic-blocks}(a) the nearly straight descending
rows of points in the larger blocks contain only the coefficients
at \emph{odd} $n$. The intervening even-index coefficients lie
close to the horizontal axis. Panel~(b) shows the alternation in
block $k=12$. Immediately after $\bar b_{156}=0$ we find
\[
 \bar b_{157}\simeq50,\qquad
 \bar b_{158}\simeq6.53\times10^{-6},\qquad
 \bar b_{159}\simeq46.
\]
The third coefficient is already large again. Panel~(c) shows how
the first coefficient grows and the second decays as $k$ increases.

\paragraph*{How far does the expansion apply?}
For small positive $g$, the rapid increase of $C_k$ competes with
the factor of $g$ in Eq.~\eqref{qa:links}. The two sums in that
equation select opposite ends of the spectrum. The first is
dominated by $W_{k,k}$ and the second by the term proportional to
$1/W_{k,0}$. From their product we obtain
(Appendix~\ref{app:weight-asymptotics})
\begin{equation}\label{qa:C-asymptotic}
 \log C_k=k^2\log4+k\log\!\left(\frac{2}{3\pi}\right)
           +\tfrac12\log k+O(1).
\end{equation}
At fixed $\beta$, the condition $gC_k\operatorname{csch}\beta\sim1$
suggests the index scale
\begin{equation}\label{qa:crossover}
 N_k\sim\frac{\log(1/g)}{\log4}\qquad(g\to0^+).
\end{equation}
This estimates when the leading term in $b_{N_k}$ ceases to be small.
The corrections to both internal and inter-block coefficients depend
on $k$, so Eq.~\eqref{qa:crossover} gives no uniform error bound or
precise onset of the breakdown. Figure~\ref{fig:quartic-perturbative}
shows that sizable corrections can appear within a block. At the
larger coupling $g=1/50$ of Fig.~\ref{fig:quartic-corrected} and
$\beta=1/4$, the leading formula already gives $b_{12}\simeq998$,
compared with the numerical value $7.79004$.

\paragraph*{Fixed positive coupling.}
We can settle the question of a permanent plateau directly from
spectral support~\cite{MuckYang2022}.

The high-energy eigenvalue asymptotics of the quartic oscillator~\cite{Shin2004} give
\begin{equation}\label{qa:diverging-gaps}
E_{m+1}-E_m\asymp g^{1/3}m^{1/3}\longrightarrow\infty\qquad(m\to\infty).
\end{equation}
Since the position operator is odd under parity, its diagonal matrix element vanishes in every energy eigenstate. On the other hand, $x|m\rangle\neq0$, so at least one $n\ne m$ has $\langle n|x|m\rangle\ne0$. Ordering the eigenvalues by increasing energy, any such transition at sufficiently large $m$ satisfies
\begin{equation}\label{qa:unbounded-support}
|E_n-E_m|\geq\min\{E_{m+1}-E_m,E_m-E_{m-1}\}\longrightarrow\infty.
\end{equation}
At any finite inverse temperature $\beta>0$, every such nonzero transition has strictly positive Wightman weight, so the thermal spectral measure has unbounded support. At the same time, the suppression of high-energy levels by the thermal exponential ensures that all fixed-order moments are finite. In particular, the inequality $|E_n-E_m|^{2r}\leq(E_n+E_m)^{2r}$ allows the polynomial factor to be bounded using part of the Boltzmann factor. Together with
\[
 \sum_n|x_{nm}|^2=\langle m|x^2|m\rangle\leq E_m
\]
the remaining sum is controlled by the finite thermal trace of the confining Hamiltonian.

A nonzero polynomial has only finitely many roots, so unbounded support guarantees that its norm under the thermal spectral measure is positive. The Lanczos recurrence thus continues to arbitrary order. If all coefficients were bounded by a common constant $B$, the symmetry of the measure would make the diagonal entries of the Jacobi matrix vanish, and its operator norm would be at most $2B$. The even moments would then satisfy $\mu_{2r}\leq(2B)^{2r}$. For any fixed $R>2B$, unbounded support gives $\mu(|\omega|\geq R)>0$ and hence $\mu_{2r}\geq R^{2r}\mu(|\omega|\geq R)$. This lower bound eventually exceeds the upper bound as $r$ increases. Hence, at fixed positive coupling,
\begin{equation}\label{qa:no-plateau}
b_n(g,\beta)>0\quad(n\geq1),\qquad
\sup_{n\geq1}b_n(g,\beta)=\infty,\qquad g>0,\quad\beta>0.
\end{equation}
This rules out a finite asymptotic plateau, including persistence
of the high plateau seen in Fig.~5 of Ref.~\cite{DuHuang2023}.
The argument allows nearly flat intervals and does not imply
$b_n\to\infty$ or determine a growth exponent at fixed $g$.

To go further, one needs the weights of the high-frequency
transitions. Bachas~\cite{Bachas:1991fd} derived exponentially
decaying upper bounds on position matrix elements between a low-lying
state and highly excited states. Cornwall and Tiktopoulos~\cite{Cornwall:1993rh} studied
$\langle 0|x|N\rangle$ semiclassically at large $N$. At finite
temperature the challenge is to combine the contributions from all
initial levels in Eq.~\eqref{eq:spectral-measure}.

\FloatBarrier
\section{The PT-symmetric negative-quartic oscillator}\label{sec:ptquartic}

How much of the block structure survives a change of sign of $g$?
We consider the PT-symmetric problem
\begin{equation}\label{eq:pt-Hg}
 H_{-s}=p_z^2+z^2-sz^4,\qquad [z,p_z]=i,\qquad s=-g>0 .
\end{equation}
On the real axis the potential tends to minus infinity as $|z|$ increases, and the exponentially decaying bound-state boundary conditions of the positive-coupling problem can no longer be imposed there. The PT-symmetric formulation of Bender and Boettcher provides a different spectral problem for such potentials~\cite{BenderBoettcher1998,BenderQuartic2006}. The coordinate $z$ is continued into the complex plane, and a contour $\Gamma$ is chosen with its ends in angular sectors (Stokes wedges) in which the wave functions can decay exponentially. For \eqref{eq:pt-Hg}, we take the pair of wedges in the lower half-plane,
\[
 -\pi<\arg z<-2\pi/3,\qquad -\pi/3<\arg z<0.
\]
The left and right ends of the contour lie in these respective wedges, and the contour is invariant under $z\mapsto-\bar z$.

The combined action of parity and time reversal is
\[
 (\mathcal{PT}\psi)(z)=\overline{\psi(-\bar z)}.
\]
Since both the potential and the decay boundary conditions are invariant under this transformation, if $\psi$ is an eigenfunction with energy $E$, then $\mathcal{PT}\psi$ is an eigenfunction with energy $E^*$. The eigenvalues are therefore either real or occur in complex-conjugate pairs. For the negative-quartic spectral problem specified above, Shin proved that all eigenvalues are real and positive~\cite{Shin2002}. The problem is also isospectral to a Hermitian double well on the real axis~\cite{BuslaevGrecchi1993,JonesMateo2006}, which we discuss in Section~\ref{sec:pt-jm}.

To see how $H_{-s}$ acts on a wave function, consider the contour
used in the Jones--Mateo transformation~\cite{JonesMateo2006},
\[
 z(\xi)=-2i\sqrt{1+i\xi},\qquad -\infty<\xi<\infty,
\]
where we take the principal square root. The two ends approach the
rays $\arg z=-3\pi/4$ and $-\pi/4$, respectively, inside the decay
wedges. Writing $\phi(\xi)=\psi(z(\xi))$, we can work in the reference
space $L^2(\mathbb R,\dd\xi)$ with the ordinary inner product
\[
 \langle\phi,\chi\rangle_0
 =\int_{-\infty}^{\infty}\phi^*(\xi)\chi(\xi)\,\dd\xi.
\]
Since $p_z=-i\partial_z$ and $\partial_z=\sqrt{1+i\xi}\,\partial_\xi$,
Eq.~\eqref{eq:pt-Hg} becomes
\[
 H_{-s}=-(1+i\xi)\partial_\xi^2-\frac{i}{2}\partial_\xi
         -4(1+i\xi)-16s(1+i\xi)^2.
\]
Taking the adjoint in this inner product changes the coefficient of
$\partial_\xi^2$ from $-(1+i\xi)$ to $-(1-i\xi)$. Thus $H_{-s}$ is
non-Hermitian in the reference space despite its real spectrum.

For time evolution to preserve probabilities, we need a physical
inner product in which $H_{-s}$ is self-adjoint. We introduce a
positive self-adjoint metric operator $\eta$ and define
\begin{equation}\label{eq:pt-physical-product}
 (f,h)_\eta=\langle\eta^{1/2}f,\eta^{1/2}h\rangle_0,\qquad
 (f,f)_\eta>0\quad(f\ne0).
\end{equation}
With $\dagger$ denoting the adjoint in the reference inner product,
the condition $H_{-s}^\dagger\eta=\eta H_{-s}$ makes $H_{-s}$
symmetric in the physical inner product on compatible domains.
Its self-adjoint realization generates unitary time evolution.
The choice of metric is generally not unique~\cite{BenderBrodyJones2002,Mostafazadeh2007}.

We compare the contour $\mathcal{CPT}$ metric with the metric
induced by the Jones--Mateo (JM) map to a Hermitian double well.
The contrast is already visible at the first step. For $\beta=1$
and $s=10^{-3}$, the same multiplication operator $z$ gives
\[
 b_1[z]=1.99604\quad\text{(contour)},\qquad
 b_1[Z]=0.02336\quad\text{(JM)},
\]
where $Z$ denotes the image of $z$ in the double well. Both
calculations use the same transition frequencies. What changes is
their relative weight, and $b_1$ measures the width of this frequency
distribution.

Table~\ref{tab:pt-compare} summarizes the results. Within the JM
metric we also consider the self-adjoint part
$X_{\rm JM}=(Z+Z^\dagger)/2$ and the local position $y$ of the double
well. We write $a_n[O]$ and $b_n[O]$ for the coefficients of a seed
$O$ and take $s\to0^+$ at fixed $n$ and $0<\beta<\infty$.

\begin{table}[!htbp]
\centering
\small\setlength{\tabcolsep}{4pt}\begin{tabular}{llcll}
\hline
Metric & Seed & $\lim a_0$ & $b_1$ & $b_2$\\
\hline
Contour $\mathcal{CPT}$ & $z$ & $0$ &
$2-3s\coth\beta+O(s^2)$ &
$2\sqrt6\,s\,\operatorname{csch}\beta+O(s^2)$\\
JM & image $Z$ & $2$ &
$\sim2e^{-\beta}\sqrt s$ &
$\sim3s$\\
JM & $X_{\rm JM}$ & $0$ &
$2-3s+o(s)$ &
$\sim3\sqrt2e^{-\beta}s^{3/2}$\\
JM & real coordinate $y$ & $0$ &
$\sim4\sqrt{s\,\operatorname{csch}(2\beta)}$ &
$4+o(1)$\\
\hline
\end{tabular}
\caption{Weak-coupling behavior at fixed $\beta$ as $s=-g\to0^+$.
The first two rows compare the original coordinate in two metrics.
The last two change the seed within the Jones--Mateo metric.}
\label{tab:pt-compare}
\end{table}

The negative quartic is a classic example of the correspondence
between ordinary differential equations and integrable models~\cite{Voros1983,DoreyTateo1999TBA,BLZ2001,DoreyTateo1999Stokes,DoreyDunningTateo2001}.
Thermodynamic Bethe ansatz and exact WKB methods give further
information on spectra and partition functions~\cite{ShuYang2026,ItoShu2024,Kamata2024}.
For the present comparison we also need the transition amplitudes.
Related dynamical probes include out-of-time-ordered correlators
of the pure negative quartic~\cite{Romatschke2024} and state spreading
in coupled PT-symmetric oscillators~\cite{Beetar2024}.
We use a positive thermal inner product for a closed system with
real energies. Other non-Hermitian Krylov constructions address
different choices of orthogonalization~\cite{Bhattacharya2024,MedinaGuerra2025}
or monitored evolution~\cite{Chakrabarti2025}.

\FloatBarrier

\subsection{Lanczos coefficients in the contour metric}\label{sec:pt-spectral}
The construction of the contour metric starts from the bilinear orthogonality of the eigenfunctions. Orienting $\Gamma$ from the left to the right decay wedge, we obtain from the two eigenvalue equations
\begin{equation}
(E_n-E_m)\psi_m\psi_n=-\frac{\dd}{\dd z}\bigl(\psi_m\psi_n'-\psi_n\psi_m'\bigr).
\end{equation}
The integral of the right-hand side is minus the boundary Wronskian, which vanishes by decay at the ends of the contour. The bilinear pairing is thus zero for distinct eigenvalues. Assuming nonzero bilinear norms, we normalize the eigenfunctions by
\begin{equation}\label{eq:pt-spmetric}
 \int_\Gamma \psi_m\psi_n\,\dd z=\delta_{mn},\qquad
 (f,h)_{\mathrm{CPT}}=\sum_n c_n^*d_n,\qquad
 c_n=\int_\Gamma\psi_n f\,\dd z ,
\end{equation}
where $f=\sum_n c_n\psi_n$ and $h=\sum_n d_n\psi_n$.
This inner product implicitly defines the corresponding metric operator
$\eta$ in Eq.~\eqref{eq:pt-physical-product}.

In a PT-invariant basis $u_n$, the normalized PT norms have signs $\sigma_n=\pm1$. The charge operator $\mathcal C u_n=\sigma_n u_n$ compensates these signs. Multiplying the negative-sign states by $i$ reverses their bilinear norms and leaves their physical norms unchanged. This gives the positive $\mathcal{CPT}$ inner product~\cite{BenderBrodyJones2002} in \eqref{eq:pt-spmetric}. On the Hilbert completion of the span of these states, the self-adjoint Hamiltonian has domain $\sum_n E_n^2|c_n|^2<\infty$.

In computing thermal correlation functions with the physical inner product, the adjoint in \eqref{eq:wightman} must be changed accordingly. For $h$ in the domain of $\eta$, the physical inner product is $(f,h)_\eta=\langle f,\eta h\rangle_0$, so the physical adjoint of an operator is
\[
 O^\ddagger=\eta^{-1}O^\dagger\eta.
\]
We denote the Wightman product with this adjoint by $(\cdot|\cdot)_{\beta,\eta}$. In an energy eigenbasis orthonormal in the physical inner product, the Liouville operator $\mathcal L=[H_{-s},\cdot]$ acts as
\[
 (\mathcal LO)_{mn}=(E_m-E_n)O_{mn},\qquad
 O_{mn}=(\psi_m,O\psi_n)_\eta.
\]
Since the gaps $E_m-E_n$ are real, $\mathcal L$ is self-adjoint in this thermal product and the three-term recursion \eqref{eq:lanczos} still applies. In particular, for the normalized spectral measure $\dd\mu(\omega)$, the first diagonal and off-diagonal coefficients are the mean and standard deviation of the frequency, respectively:
\begin{equation}\label{eq:pt-firstmoments}
 a_0=\int\omega\,\dd\mu(\omega),\qquad
 b_1^2=\int(\omega-a_0)^2\,\dd\mu(\omega).
\end{equation}
With the mean phase removed, the normalized autocorrelation
starts as $1-b_1^2t^2/2+O(t^3)$. This identifies the short-time
scale discussed by Zhang and Zhai~\cite{Zhang:2023wtr} even when
the mean frequency $a_0$ is nonzero. The same formulas apply in
the JM metric.

Since \eqref{eq:pt-spmetric} normalizes the basis, the coefficient of $\psi_m$ in the expansion of $z\psi_n$ is $\int_\Gamma\psi_m z\psi_n\,\dd z=z_{mn}$. The bilinear pairing is symmetric in its two wave functions, so
\begin{equation}\label{eq:pt-pairmatrix}
 z_{mn}=\int_\Gamma\psi_m(z)z\psi_n(z)\,\dd z=z_{nm}.
\end{equation}
Self-adjointness of $z$ would require the stronger relation $z_{mn}=z_{nm}^*$; the transpose symmetry alone already pairs the transitions $n\to m$ and $m\to n$. Since the two have opposite frequencies and equal Wightman weights, the measure is even, $\dd\mu(\omega)=\dd\mu(-\omega)$, and $a_n[z]=0$ at every defined step.

To continue the weak-coupling calculation, choose the ends of
$\Gamma$ in sectors where both the quartic wave functions and the
harmonic Gaussian decay. The central rays $-5\pi/6$ and $-\pi/6$
satisfy $\cos(2\arg z)>0$. At each fixed order the perturbative
integrands are polynomials times a Gaussian, so their contours can
be deformed to the real axis. This gives the coefficients of
Section~\ref{sec:quartic-weak-coupling} with $g=-s$. The vacuum
two-point residues exhibit the same hierarchy of odd transitions
\cite{BenderGreen2002}.

At any given order the corrections grow at most polynomially with
the level index, and the harmonic Boltzmann factors make the
thermal sums converge. We assume that this termwise continuation
gives the asymptotic expansion of each fixed thermal moment.
Convergence at each order alone does not control the summed
remainder, and the continuation need not capture contributions
exponentially small in $1/s$.

From $\mathcal L^2z=4z-8sz^3$ and the harmonic contractions~\eqref{qa:covariances}, the leading second Lanczos residual is proportional to $-s$, and its norm is proportional to $s$. The higher residuals obey the same cancellations as in \eqref{qa:cancellation}. Continuing the perturbative construction of \eqref{qa:low-order} and \eqref{qa:links} to $g=-s$ gives, for $k\geq1$ and $N_k=k(k+1)$,
\begin{equation}\label{eq:pt-mainweak}
 \begin{aligned}
 b_1[z]&=2-3s\coth\beta+O(s^2),\\
 b_{N_k}[z]&=s C_k\operatorname{csch}\beta+O(s^2),\qquad
 C_1=2\sqrt6,\quad C_2=6\sqrt{118}.
 \end{aligned}
\end{equation}
The linear correction to $b_1$ consequently changes sign across zero coupling, whereas the leading inter-block coefficients are proportional to $|g|$ on both sides. The nonzero limiting intra-block coefficients are unchanged, so the contour problem inherits the weak-coupling block structure of Section~\ref{sec:quartic}.

\subsection{The coordinate in the Jones--Mateo metric}\label{sec:pt-jm}
In the contour metric, the physical normalization of the energy eigenstates was fixed by \eqref{eq:pt-spmetric}. Suppose instead that the same orthogonal eigenstates $\psi_n$ have squared norms $h_n>0$ in another inner product in which the Hamiltonian is self-adjoint. The normalized eigenstates in the new inner product are then $\psi_n/\sqrt{h_n}$, and the matrix elements of the original coordinate become $\sqrt{h_m/h_n}\,z_{mn}$. The energies are unchanged, but the transition weights generally change.

Geyer, Heiss and Scholtz~\cite{Geyer:2007dav} showed that for a
nondegenerate spectrum the transition probabilities between energy
eigenstates are independent of the metric whenever the Hamiltonian
and the probe are self-adjoint in both metrics. Here we use $z$ as a Krylov seed
without requiring it to be self-adjoint in either metric. Under a
change of representation alone, the Hamiltonian, seed and inner
product transform together, leaving the Lanczos coefficients invariant.

The Jones--Mateo transformation $S$ maps the contour problem to a
Hermitian double well on the real $y$ axis~\cite{JonesMateo2006}.
It induces the inner product $(f,h)_{\rm JM}=\langle Sf,Sh\rangle_0$,
where the subscript $0$ now denotes the ordinary $L^2(\mathbb R,\dd y)$
inner product. The corresponding metric is $S^\dagger S$, and the
transformed Hamiltonian $h_s=SH_{-s}S^{-1}$ is
\begin{equation}\label{eq:pt-jmhamiltonian}
 h_s=p_y^2+4s(y^2-a^2)^2-2\epsilon y,\qquad
 \epsilon=\sqrt{s},\qquad a=(2\epsilon)^{-1}.
\end{equation}
The linear term $-2\epsilon y$ arises from the quantum anomaly of the contour transformation~\cite{BenderQuartic2006} and tilts the double well. Unlike in the symmetric double wells of Refs.~\cite{HuhJeongPedraza2024,ErdmengerEtAl2026}, this tilt gives a finite energy difference between the wells even at weak coupling.

As $s\to0^+$, the separation $2a=1/\sqrt{s}$ tends to infinity. In the well coordinates $y=\sigma a+q$, with $\sigma=+1$ in the right well and $\sigma=-1$ in the left, the Hamiltonian becomes
\begin{equation}
h_s=p_q^2+4q^2-\sigma+\epsilon(8\sigma q^3-2q)+4sq^4 .
\end{equation}
Denote the eigenstates localized predominantly in the right and left wells by $R_m$ and $L_m$, respectively, where $m=0,1,\ldots$ is the local oscillator quantum number. The zeroth-order local Hamiltonian $p_q^2+4q^2-\sigma$ has levels $4m+2-\sigma$. The right-well energies therefore tend to $4m+1$ and the left-well energies to $4m+3$. Adjacent levels within a well are separated by $4$, while the gap between $R_m$ and $L_m$ tends to $2$. 
The image $Z=SzS^{-1}$ of the original coordinate is distinct from the real coordinate $y$. Its matrix elements between these localized states can be found from the explicit JM transformation.

We return to the contour $z(\xi)$ introduced before
Eq.~\eqref{eq:pt-physical-product}. With $p_\xi=-i\partial_\xi$, the
similarity transformation $\rho=e^{-Q(p_\xi)/2}$ acts on the factor
$1+i\xi$ in $H_{-s}$ by
\begin{equation}
 \rho(1+i\xi)\rho^{-1}=1+i\xi-\tfrac12 Q'(p_\xi).
\end{equation}
The real function $Q$ is chosen so that
\begin{equation}
 \tfrac12Q'(p_\xi)=1-\frac{p_\xi^2-4}{2\alpha},\qquad \alpha=16s .
\end{equation}
A Fourier transformation followed by the dilation $p_\xi=\sqrt\alpha\,y$
completes the map $S$. These last two steps are unitary, so the metric
in $L^2(\mathbb R,\dd\xi)$ is $S^\dagger S=\rho^\dagger\rho=e^{-Q(p_\xi)}$.
The full transformation gives the Hamiltonian~\eqref{eq:pt-jmhamiltonian}
and the coordinate operator
\begin{equation}\label{eq:pt-Zoperator}
 Z=-2i A^{1/2},\qquad A=\frac{y^2-a^2}{2}-c_s\partial_y,\qquad
 c_s=(4\epsilon)^{-1}.
\end{equation}

The square root of the first-order differential operator $A$ admits an integral representation. Let $F(y)=2\epsilon y^3/3-y/(2\epsilon)$. Since $c_sF'(y)=(y^2-a^2)/2$, we have $A=-c_s e^F\partial_y e^{-F}$, so that
\[
 (e^{-tA}f)(y)=e^{F(y)-F(y+c_st)}f(y+c_st).
\]
On the corresponding function domain,
\[
 A^{1/2}f=\frac{1}{2\sqrt\pi}\int_0^\infty\frac{f-e^{-tA}f}{t^{3/2}}\,\dd t.
\]
Setting $d=c_st$ gives
\begin{equation}\label{eq:pt-Zkernel}
 (Zf)(y)=\frac{i\sqrt{c_s}}{\sqrt\pi}\int_0^\infty
 \frac{e^{F(y)-F(y+d)}f(y+d)-f(y)}{d^{3/2}}\,\dd d .
\end{equation}
The subtraction makes the $d=0$ endpoint integrable. Jones used the same construction for the ground-state Green functions of the pure wrong-sign quartic \cite{Jones2010}.

Despite the large separation of the wells at small $s$, the exponential in the kernel~\eqref{eq:pt-Zkernel} attains its maximum for a displacement spanning both wells. Writing $m_c=y+d/2$, we have
\begin{equation}
F(y)-F(y+d)=\frac{1}{3s}
 -\frac{\epsilon}{6}(d-2a)^2(d+4a)-2\epsilon d\,m_c^2.
\end{equation}
The maximum is at $m_c=0$ and $d=1/\epsilon=2a$, i.e. the output point $y=-a$ lies at the left well center and the input point $y+d=a$ at the right. The transition from the right to the left well thus has an exponential enhancement $e^{1/(3s)}$ absent in the reverse direction. This common factor in the dominant matrix elements cancels in the normalized spectral measure.

The factored exponent also explains why the saddle controls the
thermal moments. For $d\geq a$, removing $e^{1/(3s)}$ leaves a
factor bounded by $\exp[-(d-2a)^2/3-m_c^2]$. Thus the expansion
about the two well centers is localized on the oscillator length
scale. For $0<d<a$ the exponential is at most $e^{-5/(48s)}$
times its maximum, and the subtraction in Eq.~\eqref{eq:pt-Zkernel}
makes the integrand integrable at the endpoint. At fixed $\beta$
the Wightman factors suppress high excitations even after multiplication
by any fixed power of the energy gap. These estimates justify keeping
the saddle terms at the orders considered here.

Let $q_L=y+a$ and $q_R=y+d-a$ be the output and input displacements from the left- and right-well centers, respectively. Then $d=2a+q_R-q_L$. Expanding both the exponent and the factor $d^{-3/2}$ gives, near the maximum, a kernel proportional to
\begin{equation}
e^{-q_L^2-q_R^2}\{1+\epsilon[P(q_L)-P(q_R)]+O(s)\},\qquad P(q)=2q^3/3+3q/2.
\end{equation}
Here $e^{-q^2}$ is the local oscillator ground-state wave function up to normalization. The cubic term in $P$ comes from the exponent, and its linear term from the expansion of $d^{-3/2}$.

The first-order kernel correction must be compared with the perturbative corrections to the double-well eigenstates. In the local oscillator basis $|m\rangle$, the displacement is $q=(a_{\rm loc}+a_{\rm loc}^\dagger)/2$. The perturbation $8\sigma q^3-2q$ gives the first-order local ground-state correction
\[
 |0_\sigma\rangle=|0\rangle+\epsilon\left[-\frac{3\sigma-1}{4}|1\rangle-\frac{\sigma\sqrt6}{12}|3\rangle\right]+O(s).
\]
On the other hand, $P(q)|0\rangle=|1\rangle+(\sqrt6/12)|3\rangle$. The $+P$ correction on the left side of the kernel coincides with the left-well ($\sigma=-1$) ground-state correction. Subtracting the right-well ($\sigma=1$) ground-state correction from the $-P$ term on the right leaves only $-|1\rangle/2$. Up to a common factor, the dominant part of the coordinate in the
perturbed well basis is therefore
\[
 Z\ \propto\ |L_0\rangle\langle R_0|
       -\frac{\sqrt{s}}{2}|L_0\rangle\langle R_1|+O(s).
\]
Both transitions end in the same state. The dominant line
$R_0\to L_0$ has frequency $2-3s+O(s^2)$, using the energies
derived in Section~\ref{subsec:pt-realcoord}. The weaker line
$R_1\to L_0$ has frequency tending to $-2$. Its initial level
lies four energy units above $R_0$ in the harmonic limit, so the
Wightman weight ratio is $(s/4)e^{-2\beta}+o(s)$.

To see how these two lines determine the Lanczos coefficients, consider first the case of frequencies exactly equal to $\pm2$. Let $p_+$ and $p_-$ be the normalized weights at $+2$ and $-2$, respectively, with $p_++p_-=1$. Equation~\eqref{eq:pt-firstmoments} gives
\[
 a_0=2(p_+-p_-),\qquad b_1^2=16p_+p_-.
\]
Equal weights give $b_1=2$, whereas concentration at either frequency gives $b_1=0$. Normalizing the weights of the two dominant lines for $Z$, we find that $p_+$ approaches unity at weak coupling, with $p_-=(s/4)e^{-2\beta}+o(s)$. Including the $-3s$ correction to the dominant transition frequency, we obtain
\[
 a_0[Z]=2-(3+e^{-2\beta})s+o(s),\qquad
 b_1[Z]\sim2e^{-\beta}\sqrt{s}.
\]
The first normalized residual has its weight concentrated near $-2$, giving $a_1[Z]\to-2$. For $\widehat Z=Z/\|Z\|_{\beta,{\rm JM}}$, the first Lanczos step implies
\[
 \|(\mathcal L-2)\widehat Z\|_{\beta,{\rm JM}}^2
 =(a_0[Z]-2)^2+b_1[Z]^2\longrightarrow0.
\]
By the spectral representation and $|e^{it\omega}-e^{2it}|\leq |t||\omega-2|$, $e^{it\mathcal L}\widehat Z$ approaches $e^{2it}\widehat Z$ in the thermal norm at fixed finite time. The coordinate evolves predominantly by a phase, with suppressed propagation into new Krylov directions despite a finite transition frequency.

While $b_1$ is determined by the two principal spectral lines, $b_2$ depends on the component of $\mathcal L^2Z$ orthogonal to both $Z$ and $\mathcal L Z$. In the JM representation, $\mathcal L=[h_s,\cdot]$. The similarity transformation preserves the original coordinate identity $\mathcal L^2Z=4Z-8sZ^3$. For $d>0$, applying $Z^3=-4AZ$ to the kernel at fixed input
position gives $K_{Z^3}/K_Z=6c_s/d$. Expanding around the saddle
then gives
\begin{equation}
\frac{K_{\mathcal L^2Z}}{K_Z}=4-12s+12s^{3/2}(q_R-q_L)+O(s^2).
\end{equation}
The constant term is parallel to $Z$ and drops out upon projection. Since $q_R|0\rangle=|1\rangle/2$, the $q_R$ term corresponds to $R_1\to L_0$, the direction already generated by the first recursion step. It therefore gives no leading contribution after projection perpendicular to $Z$ and $\mathcal L Z$. The $q_L$ term, by contrast, corresponds to $R_0\to L_1$, whose frequency tends to $6$ and which has not been generated by the earlier steps. Its matrix element relative to the dominant transition has magnitude $12s^{3/2}/2$. The final level is four energy units above that of the dominant transition, giving an additional factor $e^{-\beta}$ in the thermal norm (as opposed to its square). The ratio of the second unnormalized residual norm to the initial norm gives
\[
 b_1[Z]b_2[Z]\sim6e^{-\beta}s^{3/2}.
\]
Dividing by $b_1[Z]$ yields the second coefficient. The results for the original coordinate in the JM metric are thus
\begin{equation}\label{eq:pt-jmmain}
 a_0[Z]\longrightarrow2,\qquad b_1[Z]\sim2e^{-\beta}\sqrt{s},
 \qquad b_2[Z]\sim3s.
\end{equation}
Equal weights for forward and reverse transitions can be restored in the JM representation by taking the self-adjoint part $X_{\rm JM}=(Z+Z^\dagger)/2$. Its matrix elements are Hermitian, so $a_n[X_{\rm JM}]=0$. The leading measure now has equal weights at $\pm2$, rather than a single frequency, giving $b_1[X_{\rm JM}]=2-3s+o(s)$. For a self-adjoint seed, the even spectral measure implies that $\mathcal L^2X_{\rm JM}$ is already orthogonal to $\mathcal L X_{\rm JM}$; only its projection onto $X_{\rm JM}$ must be subtracted. Both sets of transitions arising from $q_R$ and $q_L$ in the kernel expansion thus contribute to the leading residual. Each has relative thermal norm $6e^{-\beta}s^{3/2}$. Adding their squared norms and using $b_1[X_{\rm JM}]\to2$ gives
\[
 b_2[X_{\rm JM}]\sim3\sqrt2e^{-\beta}s^{3/2}.
\]
Taking the self-adjoint part of $Z$ thus restores the first harmonic-oscillator coefficient, but the second coefficient scales as $s^{3/2}$ rather than linearly as in the contour metric.

\subsection{The real coordinate of the double well}\label{subsec:pt-realcoord}

For the local coordinate $y$, the first weak link has a different
origin. In the JM representation $y=\sigma a+q$ has large diagonal matrix elements from the well centers $\sigma a$, which give a line at zero frequency. Unlike the interwell transitions induced by $Z$, the displacement $q$ connects primarily levels within the same well. The frequency-4 oscillator has $q_{m+1,m}=\sqrt{m+1}/2+O(s)$, with transition frequency approaching $4$. Summing the thermal weights of both directions with the convention of \eqref{eq:wightman} gives $c_\beta=1/[4\sinh(2\beta)]$ for the combined weight near $\pm4$. The squared norm of the initial operator is dominated by $a^2=1/(4s)$, so after normalization the mass near $\pm4$ is $4sc_\beta+o(s)$, with the remaining leading weight at zero. Hence
\[
 \mu_2\sim16(4sc_\beta),\qquad \mu_4\sim16^2(4sc_\beta).
\]
The first two nonzero moments of this even measure give
\begin{equation}
 b_1[y]\sim4\sqrt{s\operatorname{csch}(2\beta)},\qquad
 b_2[y]^2=\mu_4/\mu_2-\mu_2\longrightarrow 16 .
\end{equation}
Here the energy-diagonal part of $y$ is retained, as in Section~\ref{subsec:normalization}. Subtracting this part would instead give a leading normalized measure at $\pm4$ and a first coefficient tending to $4$.

Besides transitions between neighboring levels, anharmonic terms generate transitions across $j$ levels within a well, with frequencies approaching $\pm4j$. At fixed $j$, the leading amplitude in the unnormalized operator $y$ is of order $s^{(j-1)/2}$, while the leading squared norm is $1/(4s)$. The normalized weight of a frequency pair is therefore of order $s^j$. To determine its coefficient, use the identity for the single-well Liouvillian $\mathcal L_s=[h_s,\cdot]$:
\[
 \mathcal L_s^2q=16q+48\sigma\epsilon q^2-4\epsilon+32s q^3.
\]
At fixed $m,j$, write the leading matrix element as
\[
 \langle m+j|q|m\rangle\sim\epsilon^{j-1}d_j\sqrt{\frac{(m+j)!}{m!}},
\]
where $d_1=1/2$ follows from the harmonic-oscillator transition between adjacent levels. At leading order for $j\geq2$, only upward transitions in each factor of the quadratic and cubic terms contribute, giving
\[
 16(j^2-1)d_j=48\sigma\!\sum_{a+b=j}d_a d_b+32\!\sum_{a+b+c=j}d_a d_b d_c,
 \qquad a,b,c\geq1.
\]
Substitution and induction give $d_j=\sigma^{j-1}/2^j$. With $t=e^{-4\beta}$, using $\sum_{m\geq0}(m+j)!t^m/m!=j!/(1-t)^{j+1}$, summing the thermal weights in both directions and both wells, and dividing by the leading squared norm $1/(4s)$, we obtain the total normalized weight of the pair $\pm4j$,
\begin{equation}M_j\sim\frac{8j!\,s^j}{[8\sinh(2\beta)]^j}.\end{equation}
For an upward transition spanning $j$ levels within one well, let $m\geq0$ be the initial local oscillator level and $r=0,1$ denote the right and left wells respectively. Normalizing within this group of transitions gives the leading distribution
\begin{equation}\label{eq:pt-pj}
 p_j(m,r)=\binom{m+j}{j}(1-t)^{j+1}t^m\frac{u^r}{1+u}.
\end{equation}
Here $t=e^{-4\beta}$ and $u=e^{-2\beta}$. The binomial factor comes from $(m+j)!/m!$ in the squared leading matrix element, while $t^m$ and $u^r$ come from the initial-level and relative well thermal weights.

To determine the frequency splitting, expand the local energy through order $s=\epsilon^2$. With $V_1=8\sigma q^3-2q$, its diagonal matrix element vanishes by parity. The order-$s$ correction is the first-order contribution from $4q^4$ plus the second-order contribution from $V_1$:
\[
 E_{m,\sigma}^{(2)}=4\langle m|q^4|m\rangle+\sum_{l\ne m}\frac{|\langle l|V_1|m\rangle|^2}{4(m-l)}.
\]
Using $q=(a_{\rm loc}+a_{\rm loc}^\dagger)/2$, the sum involves only $l=m\pm1,m\pm3$ and gives
\[
 E_{m,\sigma}^{(2)}=-6m^2+(3\sigma-6)m+\tfrac32\sigma-\tfrac94.
\]
The local energy is therefore
\[
 E_{m,\sigma}=4m+2-\sigma+sE_{m,\sigma}^{(2)}+O(s^2).
\]
Taking the difference between the levels $m+j$ and $m$ and setting $\sigma=1-2r$ gives the actual transition frequency $4j+s\Delta_{m,r,j}+O(s^2)$, with 
\[
 \Delta_{m,r,j}=-3j(4m+2r+2j+1).
\]

\paragraph*{Which frequencies survive in a block?}
A single factor of $\omega$ removes the static line. The group near
$\pm4j$ carries weight of order $s^j$ and has splittings of order
$s$. Each zero at $\pm4j$ therefore supplies an extra factor of
$s^2$ in the squared norm. To reduce every group with $j<k$ to
order $s^k$ or smaller, we need at least $\lceil(k-j)/2\rceil$
such zeros at each frequency. This gives the monic polynomial
\begin{equation}\label{eq:pt-PkY}
 P_k^{(y)}(\omega)=\omega\prod_{j=1}^{k-1}
 [\omega^2-(4j)^2]^{\lceil(k-j)/2\rceil},\qquad
 N_k^{(y)}=\deg P_k^{(y)} .
\end{equation}
For example, $P_1^{(y)}=\omega$, $P_2^{(y)}=\omega(\omega^2-16)$
and $P_3^{(y)}=\omega(\omega^2-16)(\omega^2-64)$. In the third
block the zeros at $\pm4$ reduce the corresponding weight from
$O(s)$ to $O(s^3)$, the same order as the weight near $\pm12$.
The weight near $\pm8$ drops from $O(s^2)$ to $O(s^4)$ and hence
disappears from the limiting measure.

In general, for $1\leq j\leq k$ the surviving weight is of order
$s^k$ when $j$ and $k$ have the same parity and of order $s^{k+1}$
otherwise. Groups with $j>k$ are already of higher order.
Thus block $k\geq1$ contains $d_k=2\lceil k/2\rceil$ frequencies
$\pm4j$ with $j\in J_k=\{k,k-2,\ldots\}\cap\mathbb N_{>0}$.
The block lengths are $1,2,2,4,4,6,6,\ldots$ and the separating
indices are $1,3,5,9,13,19,25,\ldots$. For example,
$b_3[y]\sim12\sqrt{s\operatorname{csch}(2\beta)}$ and $b_4[y]\to8$.

\paragraph*{Weights within a block.}
The relative weights depend on how the earlier Krylov directions
resolve each group of split frequencies. For a frequency $j\in J_k$ in block $k$, set $\ell=(k-j)/2$, the multiplicity of the zero of $P_k^{(y)}$ at $4j$. In particular, for $\omega=4j+s\Delta$, one has 
\[
 P_k^{(y)}(\omega)=s^\ell B_{k,j}\Delta^\ell+O(s^{\ell+1}).
\]
Earlier blocks have generated the polynomial directions in $\Delta$ of degrees $0,1,\ldots,\ell-1$ within this group; these directions can be separated by interpolation over the finite frequencies of their respective blocks. The thermal projection thus replaces $\Delta^\ell$ by the degree-$\ell$ monic orthogonal polynomial for the distribution of transitions in this group, rather than retaining the raw moment. Let $S_{j,\ell}$ be the squared norm of the degree-$\ell$ monic orthogonal polynomial in $\Delta_{m,r,j}$ for the distribution $p_j(m,r)$. Explicitly, if $\pi_{j,\ell}(D)$ denotes this monic orthogonal polynomial, then
\[
 S_{j,\ell}=\sum_{m=0}^{\infty}\sum_{r=0}^1 p_j(m,r)\,\pi_{j,\ell}(\Delta_{m,r,j})^2.
\]
For example, $\pi_{j,0}=1$ gives $S_{j,0}=1$, while $\pi_{j,1}(D)=D-\langle\Delta\rangle_{p_j}$ gives $S_{j,1}=\operatorname{Var}_{p_j}(\Delta)$. Consider $j=1$ in block three: $P_3^{(y)}$ has a simple zero at $\omega=4$, so the leading term is proportional to $s\Delta$. Block one already contains the constant direction in this frequency group. Projecting it out leaves $s(\Delta-\langle\Delta\rangle_{p_1})$, whose squared norm depends on the variance of the splitting rather than its raw second moment. The spectral weight $s^j$ and squared residual factor $s^{2\ell}$ together give the common factor $s^k$ for every surviving frequency group. Removing it gives
\begin{equation}\label{eq:pt-Bkj}
 \begin{aligned}
 B_{k,j}&=\lim_{\omega\to4j}
 \frac{P_k^{(y)}(\omega)}{(\omega-4j)^\ell},\\
 W^{(y)}_{k,j}&=\frac{8j!}{[8\sinh(2\beta)]^j}
 B_{k,j}^2 S_{j,\ell},\qquad T_k=\sum_{j\in J_k}W^{(y)}_{k,j}.
 \end{aligned}
\end{equation}
The coefficient $B_{k,j}$ is the value at $4j$ after removing the corresponding zero factor from $P_k^{(y)}$; it is independent of temperature. For instance, $B_{3,1}=4\cdot8\cdot(16-64)=-1536$ and $B_{3,3}=12(144-16)(144-64)$. Here $W^{(y)}_{k,j}$ is the total weight of a frequency pair after removing the common factor $s^k$, and $T_k$ is the total weight of block $k$. After normalization, $+4j$ and $-4j$ each have weight $W^{(y)}_{k,j}/(2T_k)$. Write $\overline b_n[y]=\lim_{s\to0^+}b_n[y]$. Let $H_{k,l}$ denote the squared norm of the degree-$l$ monic orthogonal polynomial for this finite normalized measure, with $H_{k,0}=1$. As at positive coupling, internal coefficients follow from ratios of successive norms, while the inter-block coefficient also retains the different total weights $T_k$ and $T_{k-1}$ of adjacent blocks:
\begin{equation}\label{eq:pt-yblock}
 \overline b_{N_k^{(y)}+l}[y]^2=\frac{H_{k,l}}{H_{k,l-1}}
 \quad(1\le l<d_k),\qquad
 \lim_{s\to0^+}\frac{b_{N_k^{(y)}}[y]^2}{s}
 =\frac{T_k}{T_{k-1}H_{k-1,d_{k-1}-1}} .
\end{equation}
Block zero contains only the zero frequency, so we take $N_0^{(y)}=0$, $d_0=1$, and $T_0=H_{0,0}=1$. For $k=1$, Eq.~\eqref{eq:pt-yblock} gives $T_1=16\operatorname{csch}(2\beta)$ and $H_{1,1}=16$, recovering the direct calculation of $b_1[y]$ and $b_2[y]$. The first block with two pairs of frequencies is $k=3$. At $\beta=1$ we obtain $b_5[y]/\sqrt{s}\to14.106485$ and 
\[
 (\overline b_6[y],\overline b_7[y],\overline b_8[y])=(11.064020,4.331959,4.338387).
\]

Taking the trace of the squared Jacobi matrix in block $k$ gives
\begin{equation}\label{eq:pt-blockrms}
 \frac{1}{d_k-1}\sum_{l=1}^{d_k-1}
     \overline b_{N_k^{(y)}+l}[y]^2
 =\frac{16}{d_k-1}\sum_{j\in J_k}j^2\sim\frac{16}{3}N_k^{(y)} .
\end{equation}
Since $N_k^{(y)}\sim k^2/2$, the block root-mean-square grows on the same $\sqrt n$ scale as at positive coupling, although the block lengths, weak links and asymptotic prefactors differ.

At fixed $s>0$, the high-energy spectrum of the double well still has the asymptotic behavior of a quartic potential, with adjacent energy gaps diverging at high energy~\cite{Shin2004}. Each eigenstate also has strictly positive position variance, so at least one off-diagonal matrix element of $y$ is nonzero for each level. The argument of Eq.~\eqref{qa:unbounded-support} then gives unbounded support for the spectral measure. Since the confining potential implies $\langle m|y^2|m\rangle\leq C_s(E_m+C_s)$ for a positive constant $C_s$, the thermal exponential makes all moments finite. By the argument of Section~\ref{sec:validity}, the Lanczos chain for the real coordinate never terminates at finite order, and its coefficients are unbounded:
\[
 b_n[y]>0\quad(n\ge1),\qquad \sup_n b_n[y]=\infty.
\]

The first off-diagonal coefficients for $Z$ and $y$ both tend to zero, although their measures concentrate at different frequencies, $2$ and $0$, respectively. For $y$, the first recursion step selects intrawell transitions with frequencies approaching $\pm4$, accounting for $b_2[y]\to4$ rather than $b_2[Z]\to0$.

\FloatBarrier
\subsection{Numerical checks}\label{sec:pt-numerics}
\begingroup
\setlength{\intextsep}{9pt plus 2pt minus 2pt}
\setlength{\abovecaptionskip}{6pt}
\paragraph*{Contour calculation.}
On $-L\leq q\leq L$ we use
\[
 z(q)=q-i\lambda_\Gamma(\sqrt{q^2+25}-5),\qquad
 f_j(q)=P_j(q/L)-P_{j+2}(q/L),
\]
where $P_j$ is the Legendre polynomial and $j=0,\ldots,N-1$.
The basis functions vanish at both endpoints. With $J=\dd z/\dd q$,
the generalized eigenvalue problem $K u_n=E_n M u_n$ has matrices
\begin{equation}\label{eq:pt-matrices}
 M_{ij}=\int Jf_if_j\,\dd q,\qquad
 K_{ij}=\int [J^{-1}f_i'f_j'+J(z^2+gz^4)f_if_j]\,\dd q .
\end{equation}
The normalization $u_n^T M u_n=1$ fixes the scale of the eigenvectors, after which the matrix elements \eqref{eq:pt-pairmatrix} are evaluated. We use $2N+10$ Gauss--Legendre nodes and machine precision.
For Table~\ref{tab:pt-spectral} we use $(\lambda_\Gamma,L,N)=(0,23,380)$
at positive coupling. At negative coupling $\lambda_\Gamma=0.35$ and
$L=\max(24,1.45/\sqrt{s})$, with $N=470$ for the first two values of
$s$ and $N=660$ for the smallest. Table~\ref{tab:pt-spectral} gives the first two coefficients at $\beta=1$ as $s$ decreases. On both sides, $b_2/s$ approaches $2\sqrt6\operatorname{csch}\beta$. At $s=0.00025$, the negative-coupling values $(b_3,b_4,b_5)=(3.45981,3.99605,3.46158)$ approach the limiting block coefficients in \eqref{qa:cubic-block}.

\begin{table}[htbp]
\centering\small
\begin{tabular}{rrrrr}
\hline
$s$ & $b_1(+s)$ & $b_1(-s)$ & $b_2(+s)/s$ & $b_2(-s)/s$\\
\hline
$0.00100$ & $2.0039164$ & $1.9960376$ & $4.117168$ & $4.221969$\\
$0.00050$ & $2.0019638$ & $1.9980247$ & $4.142673$ & $4.195057$\\
$0.00025$ & $2.0009833$ & $1.9990138$ & $4.155594$ & $4.181784$\\
\hline
$s\to0$ & $2$ & $2$ & $4.168630$ & $4.168630$\\
\hline
\end{tabular}
\caption{Comparison of the real-axis oscillator at $g=+s$ and the PT-contour oscillator at $g=-s$ in the $\mathcal{CPT}$ metric. The seed is the original coordinate in both cases. The sums retain the lowest 20 levels at $\beta=1$.}
\label{tab:pt-spectral}
\end{table}

At $s=0.0005$ we also vary the temperature, using $N=540$ and
26 retained levels, with $\lambda_\Gamma=0.32$ on the negative side.
The last column gives the prediction $2\sqrt6\operatorname{csch}\beta$.

\begin{center}\small
\begin{tabular}[b]{lccc}
\hline
$\beta$ & positive $b_2/s$ & negative $b_2/s$ & prediction\\
\hline
$0.7$ & $6.40914$ & $6.50818$ & $6.45806$\\
$1.5$ & $2.28773$ & $2.31399$ & $2.30077$\\
\hline
\end{tabular}
\end{center}

At $g=-0.0005$ and $\beta=1$ we varied the basis size, number of
retained levels and contour bend together. Changing these parameters
from $(580,20,0.32)$ to $(640,21,0.36)$ changes $b_2$ by
$5\times10^{-13}$ and $b_6$ from $0.0279346413$ to $0.0279346489$.
The coarsest run, $(440,18,0.30)$, gave $b_6=0.03199$. The higher
link is therefore more sensitive to the resolution, although the
finest two runs agree well.

\paragraph*{Jones--Mateo coordinate.}
For $Z$ and $X_{\rm JM}$ we diagonalize $h_s$ on $|y|\leq a+8$
using a nine-point finite difference formula. We remove the common
factor $e^{1/(3s)}$ before evaluating Eq.~\eqref{eq:pt-Zkernel}
on the grid. For Table~\ref{tab:pt-jmnum} we use 35 levels and a
grid spacing of approximately $0.06$. Figure~\ref{fig:pt-jm-ratios} compares the numerical
coefficients with the leading terms in Table~\ref{tab:pt-compare}
using 35--42 levels and grid spacings between $0.05$ and $0.07$.
At $s=10^{-4}$ all three ratios lie within $0.13\%$ of unity.

\begin{table}[htbp]
\centering\small
\begin{tabular}{rrrrr}
\hline
$s$ & $a_0[Z]$ & $b_1[Z]/\sqrt s$ & $b_2[Z]/s$ & $b_2[X_{\rm JM}]/s^{3/2}$\\
\hline
$0.00100$ & $1.9968542$ & $0.738791$ & $3.02185$ & $1.58064$\\
$0.00050$ & $1.9984297$ & $0.737270$ & $3.01086$ & $1.57065$\\
$0.00025$ & $1.9992155$ & $0.736513$ & $3.00541$ & $1.56570$\\
\hline
$s\to0$ & $2$ & $0.735759$ & $3$ & $1.56078$\\
\hline
\end{tabular}
\caption{First JM coefficients at $\beta=1$. The last row gives the
weak-coupling predictions for the scaled quantities.}
\label{tab:pt-jmnum}
\end{table}

\begin{figure}[!htb]
\centering
\includegraphics[width=.95\linewidth,trim=0 6bp 0 6bp,clip]{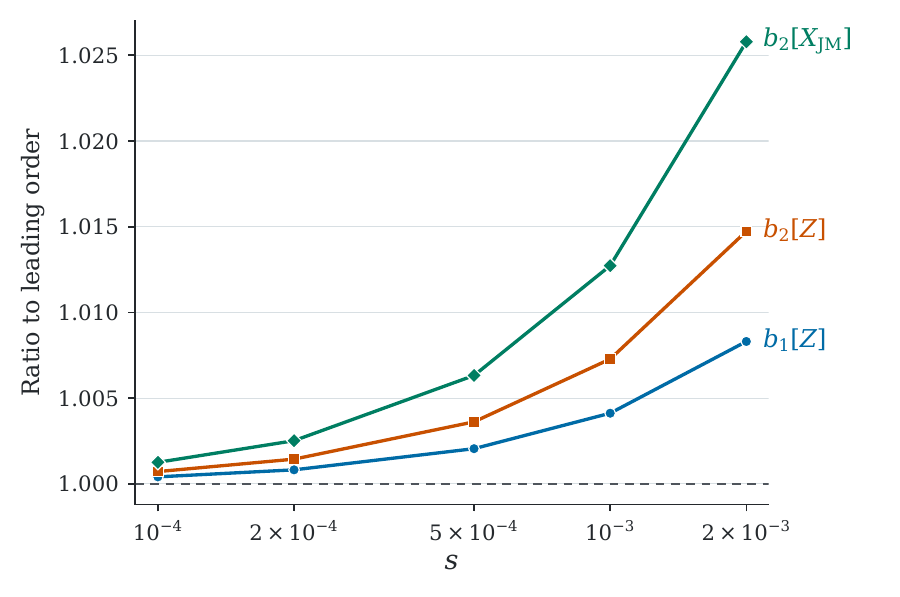}
\caption{Weak-coupling test for $Z$ and its self-adjoint part
$X_{\rm JM}$ in the Jones--Mateo metric at $\beta=1$.
Dividing by the leading terms in Table~\ref{tab:pt-compare} gives
$b_1[Z]/(2e^{-1}\sqrt{s})$ (circles),
$b_2[Z]/(3s)$ (squares) and $b_2[X_{\rm JM}]/(3\sqrt{2}\,e^{-1}s^{3/2})$
(diamonds). The dashed line marks the predicted limit of unity
as $s\to0^+$.}
\label{fig:pt-jm-ratios}
\end{figure}
\FloatBarrier

\paragraph*{Real coordinate.}
For the three couplings in Fig.~\ref{fig:pt-y-chain}, we use separate
oscillator bases of 96 states centered at $+a$ and $-a$. We combine
the intrawell transition weights up to $E-E_0<88$ and retain the
diagonal line at zero frequency. This approximation neglects tunneling
between the wells.

The dependence on $s$ distinguishes a weak link from a local minimum
within a block. For example, as $s$ decreases from $10^{-6}$ to
$10^{-8}$, $b_9[y]$ falls from $0.263$ to $0.0263$, while $b_{11}[y]$
changes only from $0.828$ to $0.826$.

\begin{figure}[!htb]
\centering
\includegraphics[width=.95\linewidth,trim=0 6bp 0 6bp,clip]{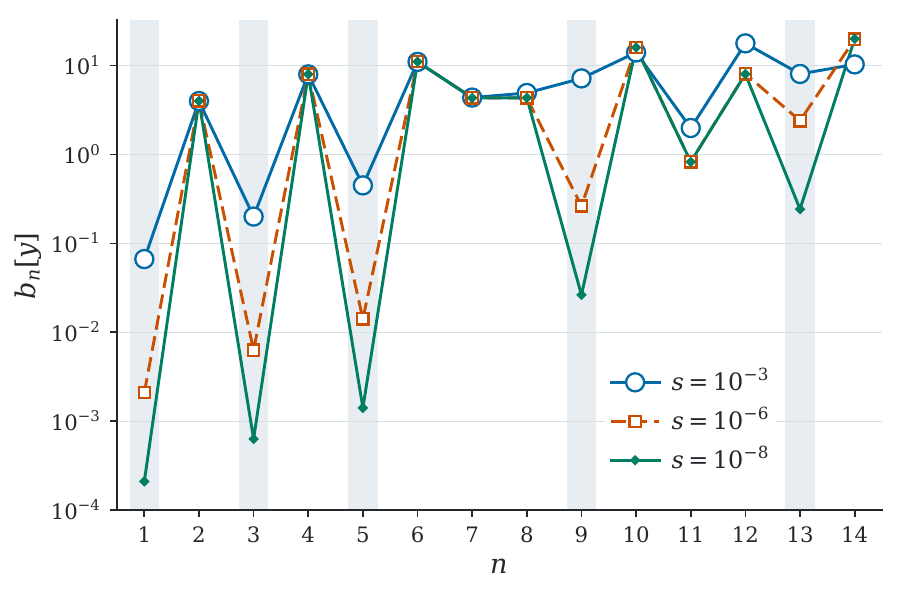}
\caption{Lanczos coefficients of the real coordinate $y$ of the
Jones--Mateo double well at $\beta=1$. The shaded bands mark the
weak links at $n=1,3,5,9,13$, where Eq.~\eqref{eq:pt-yblock} predicts
$b_n[y]\propto\sqrt{s}$ as $s\to0^+$. The vertical scale is logarithmic.}
\label{fig:pt-y-chain}
\end{figure}
\FloatBarrier

At $s=1/50$ we diagonalize the full double well in a single
oscillator basis centered at the origin. We vary the choice of basis
$(N,\Omega)$, the energy window and the input precision separately. The stability index $n$ in Table~\ref{tab:pt-yfixed} is the largest order for which the relative change of every coefficient through $n$ is below $10^{-3}$ under all three variations. At $\beta=0.125$, 78 of the 80 target coefficients meet this criterion.

\begin{table}[htbp]
\centering\small
\begin{tabular}{rrrrrr}
\hline
$\beta$ & stable through $n$ & $b_1[y]$ & $b_{20}[y]$ & $b_{40}[y]$ & $b_{80}[y]$\\
\hline
$0.125$ & $78$ & $1.23408$ & $41.36790$ & $96.64618$ & ---\\
$0.25$ & $80$ & $0.83534$ & $35.25601$ & $80.87687$ & $186.06030$\\
$0.5$ & $80$ & $0.54278$ & $30.29381$ & $65.16911$ & $146.95809$\\
$1$ & $80$ & $0.31022$ & $23.53460$ & $48.82553$ & $109.62878$\\
\hline
\end{tabular}
\caption{Real coordinate $y$ at fixed $s=1/50$. A sequence is called stable through $n$ when every coefficient from the first onward changes by less than $10^{-3}$ relative error under basis, energy-window, and precision changes.}
\label{tab:pt-yfixed}
\end{table}
\FloatBarrier
\endgroup

\section{Conclusions}\label{sec:conclusions}

The position operator of a weakly anharmonic oscillator gives
a particularly simple example of how spectral weights control
operator growth. A quartic perturbation splits the harmonic
transition frequencies and brings higher odd harmonics into the
position correlator. Together these effects generate blocks of
$2,4,6,\ldots$ sites. The limiting Lanczos coefficients within
each block are independent of temperature. Between blocks, the
leading term in $b_{N_k}$ is $gC_k\operatorname{csch}\beta$, with
$N_k=k(k+1)$.

In the limit $g\to0^+$ at fixed $n$, the first two coefficients
in block $k$ have the large-$k$ behavior $\bar b_{N_k+1}\sim4k$ and
$\bar b_{N_k+2}\sim48\sqrt{2\pi}\,4^{-k}$. The first nearly reaches
the $4\sqrt n$ envelope and the second becomes exponentially small.
The block root mean square grows as $\sqrt{8n/3}$. None of these
large-index statements applies directly to the chain at fixed
coupling. The rapid growth of $C_k$ limits the usefulness of the
leading expansion, as illustrated by Fig.~\ref{fig:quartic-perturbative}.
At any fixed $g>0$, unbounded spectral support rules out termination
and a permanent plateau. The growth rate in this regime remains open.

For the local $\mathbb P^1\times\mathbb P^1$ and $\mathbb P^2$ models, the discrete symmetries of the quantized mirror curves imply that the Wightman norm of $e^x$ is finite precisely for $\beta>2$. The revised calculations yield nearly linear envelopes for this operator at $\beta=3,4$ over the resolved ranges. For the positive quartic oscillator, the large plateau in our earlier calculation disappears. Small errors in high-frequency matrix elements can create an
artificial exponential tail in the thermal measure. Truncating the
spectrum can then turn the apparent growth into a
plateau~\cite{Camargo:2022rnt}. Our tests do not isolate the source
of the earlier plateau.

The difference between the growth profiles may be related to the classical dynamics. At large phase-space coordinates, the classical Calabi--Yau Hamiltonians approach the maximum of their linear exponents. The high-energy contours are approximately polygonal and the velocities are nearly constant away from the rounded corners. Together with the quantum counting function $N(E)\sim CE^2$~\cite{Laptev2016}, this suggests a relatively smooth thermal spectral envelope. The nearly linear Lanczos coefficients over the probed range are consistent with an exponential envelope~\cite{Parker2019,Nandy2025}. By contrast, the classical frequency of the positive quartic oscillator increases from $2$ near the minimum to a scale proportional to $g^{1/4}E^{1/4}$ when the quartic term dominates. Successive moments probe different parts of this energy-dependent crossover. For the pure quartic oscillator,
Sadhasivam, Rost and Althorpe~\cite[Eqs.~(22)--(25)]{SadhasivamRostAlthorpe2026}
estimated the high-energy position matrix elements using WKB theory.
For $H_g=p^2+x^2+gx^4$, it remains to determine how the transition
amplitudes and the level density together set the large-$n$ growth
of $b_n$ at fixed $g>0$.

The PT-symmetric oscillator illustrates how much a spectral weight
can matter. In the contour metric the two lines near $\pm2$ have
equal leading weights and $b_1[z]\to2$. In the Jones--Mateo metric
the line near $+2$ dominates. The much weaker line near $-2$
determines the width $b_1[Z]\sim2e^{-\beta}\sqrt{s}$. Taking the
self-adjoint part of $Z$ restores the two leading lines with equal
weights but gives $b_2$ of order $s^{3/2}$. For the real coordinate
$y$ the dominant line is static. Removing it in the first recursion
step reveals intrawell transitions near $\pm4$, so $b_2[y]\to4$.
These differences arise from the choice of metric and seed. A
consistent change of representation preserves the transition weights.
At fixed $s>0$ the off-diagonal coefficients for $y$ are unbounded.
Whether the same holds for $Z$ remains open.

\vspace{0.2in} {\leftline {\bf Acknowledgments}}
\nopagebreak
The authors used AI tools to assist with calculations, derivations
and manuscript preparation. MH primarily used GPT-6, GPT-6.2 and
GPT-6.3 Astra. BD used only Chinese AI models, including GLM and DeepSeek.
The authors take responsibility for the arguments and the final text.
MH acknowledges support from the National Natural Science Foundation
of China under Grants No.~12325502 and No.~12247103. BD acknowledges
support from the Independent Research Fund of the National University
of Defense Technology.

\appendix

\section{Weyl symbols and thermal Wick ordering}\label{app:weyl}

\subsection{Weyl symbols and the Liouvillian}

Repeated commutation with $H_g$ generates products of position and momentum in different orders. To keep track of the polynomial degree, we write $\hat x,\hat p$ for the operators satisfying $[\hat x,\hat p]=i$ and $x,p$ for the commuting phase-space variables. Weyl quantization, denoted by $\operatorname{Op}_{\rm W}$, maps a monomial $x^ap^b$ to the completely symmetrized product of $a$ factors of $\hat x$ and $b$ factors of $\hat p$. For instance,
\[
 \operatorname{Op}_{\rm W}(x^2p)=\frac{\hat x^2\hat p+\hat x\hat p\hat x+\hat p\hat x^2}{3}.
\]
If $\hat A=\operatorname{Op}_{\rm W}(f)$, the function $f$ is called the Weyl symbol of $\hat A$. Operator multiplication is represented by the star product. For $\hat B=\operatorname{Op}_{\rm W}(u)$, we have $\hat A\hat B=\operatorname{Op}_{\rm W}(f\star u)$, where
\[
 f\star u=f\exp\!\left[\frac{i}{2}\left(\overleftarrow\partial_x\overrightarrow\partial_p-\overleftarrow\partial_p\overrightarrow\partial_x\right)\right]u.
\]
The left and right arrows indicate derivatives acting on $f$ and $u$, respectively. For polynomials the expansion of the exponential terminates. Interchanging $f$ and $u$ reverses the sign of the antisymmetric differential operator in the exponential, leaving only odd derivative orders in the star commutator.

For $h_g=p^2+x^2+gx^4$, only the first and third derivatives contribute, giving
\begin{align*}
 h_g\star f-f\star h_g
 &=i\bigl(\partial_xh_g\,\partial_pf-\partial_ph_g\,\partial_xf\bigr)\\
 &\quad-\frac{i}{24}\,\partial_x^3h_g\,\partial_p^3f.
\end{align*}
In the cubic derivative term, the mixed derivatives of $h_g$ and its third derivative with respect to $p$ vanish. Using
\[
 \partial_xh_g=2x+4g x^3,\qquad
 \partial_ph_g=2p,\qquad \partial_x^3h_g=24g x,
\]
we recover Eq.~\eqref{qa:weyl-L}. The first-order differential operator is $i$ times the classical Poisson bracket, while the third derivative is the quantum correction. When acting nontrivially on a monomial $x^ap^b$, $x^3\partial_p$ increases the total degree by two and $x\partial_p^3$ decreases it by two. It is this difference that permits the calculation of the highest-degree component $S_k$ of $U_k$ from classical dynamics in Section~\ref{sec:quartic-weak-coupling}.

\subsection{Thermal Wick ordering}\label{app:wick}

The thermal projection in Section~\ref{sec:blocks} is performed with respect to the harmonic-oscillator inner product. We derive its realization in terms of Wick polynomials and calculate their norms. For $H_0=2a^\dagger a+1$, the thermal occupation number is $\bar n=(e^{2\beta}-1)^{-1}$. The ordinary thermal expectation values are
\[
 \langle x^2\rangle_\beta=\langle p^2\rangle_\beta=\bar n+\tfrac12=v,
 \qquad \langle xp+px\rangle_\beta=0.
\]
The Wightman inner product instead inserts half a thermal factor between the two operators. From $a|m\rangle=\sqrt m|m-1\rangle$ and $E_m=2m+1$ we find
\[
 (a|a)_\beta=\frac{\sum_{m\geq1}m e^{-2\beta m}}{Z_\beta}
 =\frac{1}{2\sinh\beta}=c,
 \qquad (a^\dagger|a^\dagger)_\beta=c,
\]
where $Z_\beta=\sum_{m\geq0}e^{-\beta(2m+1)}$, and $(a|a^\dagger)_\beta=0$. In the $x,p$ basis the cross contractions are therefore $(x|x)_\beta=(p|p)_\beta=c$ and $(x|p)_\beta=0$. The distinct covariances $v$ and $c$ describe contractions within a single Weyl polynomial and contractions between the two polynomials in the Wightman inner product, respectively.

For real formal parameters $t=(t_x,t_p)$, define the generating function
\begin{equation}\label{qa:Wick-definition}
 G_v(t)=:e^{t_xx+t_pp}:_v
 =\exp\!\left[t_xx+t_pp-\frac{v}{2}(t_x^2+t_p^2)\right].
\end{equation}
Differentiation with respect to $t_x,t_p$ at the origin gives the Wick polynomials. For example, $:x^3:_v=x^3-3vx$. The subtracted term comes from the three internal pairings, each contributing $vx$. Since $(x|x^3)_\beta=3vc$, it also equals the orthogonal projection of $x^3$ onto $x$.

More generally, the harmonic thermal state is Gaussian, and the Weyl quantization of the exponential of a linear function is the exponential of the corresponding linear operator. Let $A=t_x\hat x+t_p\hat p$ and $B=s_x\hat x+s_p\hat p$. Then
\[
 (e^A|e^B)_\beta=\left\langle e^{A_+}e^B\right\rangle_\beta,
 \qquad A_+=e^{\beta H_0/2}A e^{-\beta H_0/2}.
\]
Since $A_+$ is again linear in position and momentum, its commutator with $B$ is a scalar. The Baker--Campbell--Hausdorff formula and the Gaussian expectation value give
\[
 \left\langle e^{A_+}e^B\right\rangle_\beta
 =\exp\!\left[\tfrac12\langle A_+^2\rangle_\beta+\tfrac12\langle B^2\rangle_\beta+\langle A_+B\rangle_\beta\right].
\]
The first two terms are $v|t|^2/2$ and $v|s|^2/2$, while the third is $c(t_xs_x+t_ps_p)$. The exponential factors in Eq.~\eqref{qa:Wick-definition} cancel the first two terms, giving
\[
 (G_v(t)|G_v(s))_\beta=\exp[c(t_xs_x+t_ps_p)].
\]
Every term on the right has the same total degree in $t$ and $s$. Wick polynomials of different total degrees are thus mutually orthogonal.

On passing to the basis $z=x+ip,\bar z=x-ip$, the coefficients on the left are complex conjugated. The cross contractions become
\[
 (z|z)_\beta=(\bar z|\bar z)_\beta=2c,
 \qquad (z|\bar z)_\beta=(\bar z|z)_\beta=0.
\]
The inner product of $:z^a\bar z^b:_v$ and $:z^{a'}\bar z^{b'}:_v$ consequently vanishes unless $a=a'$ and $b=b'$. When the indices coincide, there are $a!$ pairings for the $z$ factors and $b!$ pairings for the $\bar z$ factors, yielding
\[
 (:z^a\bar z^b:_v|:z^{a'}\bar z^{b'}:_v)_\beta
 =\delta_{aa'}\delta_{bb'}a!b!(2c)^{a+b}.
\]
This proves Eq.~\eqref{qa:Wick-norm}. Wick ordering preserves the highest-degree term of a monomial and modifies only terms whose degrees are lower by even integers. For the homogeneous polynomial $S_k$ of degree $2k+1$, Wick ordering thus subtracts its orthogonal projection onto $\mathscr F_{2k-1}$, the space spanned by the preceding blocks. Moreover, the Gaussian covariance $v$ is invariant under phase-space rotations, so the Wick polynomial retains the $\mathcal L_0$ eigenfrequency of the original monomial. The spectral weights of $:S_k:_v$ can therefore be computed harmonic by harmonic.

\section{Weak-coupling construction for the quartic oscillator}

\subsection{Cancellation of lower perturbative orders}\label{app:seed-resolvent}

We derive the multiplicities of the zeros in Eq.~\eqref{qa:Pk}
by expanding the resolvent of $\mathcal L_g$. Write
$\mathcal L_g=\mathcal L_0+g\mathcal V$, where
$\mathcal V=[x^4,\cdot]$. The harmonic resolvent
$R_0(\zeta)=(\zeta-\mathcal L_0)^{-1}$ acts on Weyl monomials as
\[
 R_0(\zeta)z^a\bar z^b=\frac{z^a\bar z^b}{\zeta-2(b-a)}.
\]
On odd polynomials of degree at most $2j+1$ its poles are
$\pm2,\pm6,\ldots,\pm(4j+2)$. All are simple, even when several
monomials have the same frequency. Factoring
\[
 \zeta-\mathcal L_g=(1-g\mathcal V R_0)(\zeta-\mathcal L_0)
\]
and expanding the inverse in powers of $g$ gives
\begin{equation}\label{qa:formal-resolvent}
\begin{gathered}
 (\zeta-\mathcal L_g)^{-1}x\sim\sum_{r\geq0}g^r F_r(\zeta),\\
 F_r(\zeta)=R_0(\zeta)(\mathcal V R_0(\zeta))^r x.
\end{gathered}
\end{equation}
Reading $F_r$ from right to left, each $\mathcal V$ raises the
degree by at most two, while $R_0$ preserves it. After $j$
insertions of $\mathcal V$, the next resolvent acts on polynomials
of degree at most $2j+1$. A pole at $\pm(4\ell+2)$ can therefore
occur only in the last $r-\ell+1$ resolvent factors for $\ell\leq r$.
For example,
\[
 F_0(\zeta)=\frac{\zeta x-2ip}{\zeta^2-4},
\]
and $F_1$ has at most double poles at $\pm2$ and simple poles at
$\pm6$.

For $r<k$, a zero of multiplicity $k-\ell$ at each of
$\pm(4\ell+2)$ thus cancels every pole there. Multiplying by
$P_k$ makes each $P_kF_r$ with $r<k$ a polynomial in $\zeta$.
To see the consequence, expand the resolvent at infinity. For
any polynomial $P$,
\[
 [\zeta^{-1}]\left(P(\zeta)\sum_{j\geq0}
 \frac{\mathcal L_g^j x}{\zeta^{j+1}}\right)=P(\mathcal L_g)x,
\]
where $[\zeta^{-1}]$ extracts the coefficient of $\zeta^{-1}$.
Since a polynomial has no such term, $P_k(\mathcal L_g)x$ vanishes
through order $g^{k-1}$, proving Eq.~\eqref{qa:cancellation}.

For $k=2$, using $(\mathcal L_g^2-4)x=8gx^3$ gives
\begin{equation}
 P_2(\mathcal L_g)x=8g(\mathcal L_g^2-4)(\mathcal L_g^2-36)x^3.
\end{equation}
Write $\mathcal L_g^2=\mathcal A+g\mathcal B+O(g^2)$, with
$\mathcal A=\mathcal L_0^2$ and
$\mathcal B=\mathcal L_0\mathcal V+\mathcal V\mathcal L_0$.
Since $x^3$ contains only the frequencies $\pm2,\pm6$,
$(\mathcal A-4)(\mathcal A-36)x^3=0$. The coefficient of $g^2$ is
\[
 U_2=8\bigl[(\mathcal A-4)\mathcal B+
                \mathcal B(\mathcal A-36)\bigr]x^3.
\]
Keeping the indicated order of the factors, Eq.~\eqref{qa:weyl-L}
gives
\begin{align*}
 (\mathcal A-4)\mathcal Bx^3&=384x^5-1920x^3p^2,\\
 \mathcal B(\mathcal A-36)x^3&=192x^5-2112x^3p^2+288x.
\end{align*}
Hence $U_2=4608x^3(x^2-7p^2)+2304x$. The first term is $S_2$
in Eq.~\eqref{qa:seed-examples}. The second comes from the quantum
third derivative and is removed by projection onto the complement
of the earlier blocks.

\subsection{Classical action-angle variables and harmonics}\label{app:classical-harmonics}

For the highest-degree component $S_k$, it suffices to use the classical Liouvillian $\mathcal L_{\rm cl}=i\{h_g,\cdot\}$. In action-angle variables, calculating $P_k(\mathcal L_{\rm cl})x$ amounts to finding the oscillation frequency and the Fourier amplitudes of the position along a periodic orbit.

The harmonic action and angle are
\[
 I_0=\frac{x^2+p^2}{2},\qquad
 x=\sqrt{2I_0}\cos\theta_0,\qquad p=-\sqrt{2I_0}\sin\theta_0,
 \qquad \{\theta_0,I_0\}=1.
\]
The quartic perturbation introduces angle dependence into the Hamiltonian,
\begin{equation}
 h_g=2I_0+g I_0^2\bigl(\tfrac32+2\cos2\theta_0+\tfrac12\cos4\theta_0\bigr).
\end{equation}
We choose a new action $I$ so that the Hamiltonian depends only on $I$ through first order. To this end, take the type-II generating function
\[
 F_2(\theta_0,I)=\theta_0 I-\tfrac{g}{2}I^2\left(\sin2\theta_0+\tfrac18\sin4\theta_0\right).
\]
The canonical transformation is given by $I_0=\partial_{\theta_0}F_2$ and $\theta=\partial_I F_2$. In particular,
\[
 I_0=I-\tfrac{g}{2}I^2\left(2\cos2\theta_0+\tfrac12\cos4\theta_0\right).
\]
Substituting into $h_g$ cancels the angle dependence at first
order, leaving $h_g(I)=2I+\tfrac32 gI^2+O(g^2)$. Hamilton's
equation gives
\begin{equation}
 \Omega(I)=\partial_I h_g(I)=2+3gI+O(g^2).
\end{equation}
Along the orbit $I$ is constant and
$\mathcal L_{\rm cl}=-i\Omega(I)\partial_\theta$. The Fourier
index $q$ thus corresponds to the physical frequency $q\Omega(I)$.

With $\theta=0$ at the right turning point, the orbit satisfies
$x(-\theta)=x(\theta)$ and $x(\theta+\pi)=-x(\theta)$.
Its Fourier series contains only odd indices, with equal amplitudes
at opposite signs. At fixed $I$, the equation of motion
$\ddot x+4x+8gx^3=0$ gives
\begin{equation}
 \begin{gathered}
 \Omega^2\partial_\theta^2 x+4x+8gx^3=0,\\
 x=\sum_{j\geq0}g^j x_j(I,\theta),\qquad
 x_0=\sqrt{I/2}\,(e^{i\theta}+e^{-i\theta}).
 \end{gathered}
\end{equation}
At order $g^r$ the largest possible Fourier index is $2r+1$.
Indeed, if the bound holds at lower orders, each cubic product
$x_ax_bx_c$ with $a+b+c=r-1$ has index at most
$2(a+b+c)+3=2r+1$. Corrections to the frequency multiply
derivatives of lower-order terms and cannot reach this index.

Write the coefficient of $e^{i(2r+1)\theta}$ in $x_r$ as
$\kappa_r I^{r+1/2}$. Only the highest positive harmonic of each
factor in $x_ax_bx_c$ contributes. The three powers of $I$ then
add to $r+1/2$, and the equation of motion gives
\begin{equation}\label{qa:harmonics}
 \begin{gathered}
 4[(2r+1)^2-1]\kappa_r=8\sum_{a+b+c=r-1}
 \kappa_a\kappa_b\kappa_c\quad(r\geq1),\\
 \kappa_0=\frac1{\sqrt2},\qquad \kappa_r=\frac1{\sqrt2\,8^r}.
 \end{gathered}
\end{equation}
The last equality follows by induction. For $\kappa_j=8^{-j}/\sqrt2$
at $j<r$, each of the $r(r+1)/2$ ordered triples contributes
$1/(2\sqrt2\,8^{r-1})$ to the sum. Dividing the right-hand side
by $16r(r+1)$ gives the stated $\kappa_r$.

Thus $a_{2r+1}=g^r I^{r+1/2}/(\sqrt2\,8^r)+O(g^{r+1})$.
Together with the shift of $\Omega(I)$, this determines the
amplitudes in Eq.~\eqref{qa:A}.

\subsection{Quantum transition amplitudes}\label{app:quantum-transitions}

We write $H_g=H_0+gx^4$ with $H_0=2a^\dagger a+1$ and $x=(a+a^\dagger)/\sqrt2$. The first-order energy shift is $g\|x^2|m\rangle\|^2$. From
\[
 \begin{aligned}
 x^2|m\rangle=\tfrac12\bigl[&\sqrt{m(m-1)}|m-2\rangle+(2m+1)|m\rangle\\
 &+\sqrt{(m+1)(m+2)}|m+2\rangle\bigr],
 \end{aligned}
\]
we obtain $\langle m|x^4|m\rangle=3(2m^2+2m+1)/4$. Taking the difference of the energies of two levels separated by $q=2r+1$ gives Eq.~\eqref{qa:level-splitting}.

The position matrix elements can be obtained by formally diagonalizing $H_g$ order by order with unitary transformations and transforming $x$ in the same way. At order $j$, an anti-Hermitian generator $G_j$ eliminates the remaining off-diagonal terms. The corresponding commutator equation is solved using
\[
 [H_0,(a^\dagger)^u a^v]=2(u-v)(a^\dagger)^u a^v.
\]
For $u\ne v$ the generator coefficient is determined by division by the nonzero factor $2(u-v)$. A commutator of two polynomials has degree at most the sum of their degrees minus two, since the highest-degree part of the ordinary product cancels. The Baker--Campbell--Hausdorff expansion then gives a degree bound $2j+2$ on the Hamiltonian correction and its generator at order $g^j$, and a bound $2j+1$ on the transformed position at the same order. For instance, the first-order generator is at most quartic, and its commutator with $x$ is at most cubic. In nested commutators, each additional generator of order $g^j$ increases the degree by at most $2j$, so the bounds are preserved at higher orders.

An upward transition by $q=2r+1$ oscillator levels requires a monomial with $u-v=q$. It is absent below order $g^r$, and at order $g^r$ the only contributing monomial is $(a^\dagger)^q$. Between perturbative eigenstates of $H_g$, with phases continued from the harmonic basis, the matrix element thus has the form
\[
 \langle m+q|x|m\rangle
 =g^r d_r\sqrt{\frac{(m+q)!}{m!}}+O(g^{r+1}).
\]
The coefficient $d_r$ of the pure raising monomial is independent
of $m$. Taking matrix elements of $\mathcal L_g^2x=4x+8gx^3$ gives
\[
 \bigl[(E_{m+q}-E_m)^2-4\bigr]x_{m+q,m}=8g(x^3)_{m+q,m}.
\]
For $r\geq1$, the leading term on the left uses the zeroth-order energy difference $2q$. At order $g^{r-1}$ in $x^3$, the three position factors have orders $i,j,l$ satisfying $i+j+l=r-1$. The largest possible upward separation is $(2i+1)+(2j+1)+(2l+1)=q$. Achieving this separation at the indicated order requires all three factors to be their pure raising monomials. Their product is proportional to $(a^\dagger)^q$, so the factorial matrix-element factor is common to both sides. Cancelling it, we find
\[
 4(q^2-1)d_r=8\sum_{i+j+l=r-1}d_i d_j d_l.
\]
The initial value $d_0=1/\sqrt2$ is fixed by the harmonic matrix
element. The recurrence and initial value coincide with those of
Eq.~\eqref{qa:harmonics}, so $d_r=\kappa_r=1/(\sqrt2\,8^r)$.
This gives Eq.~\eqref{qa:transition}.

\section{Inter-block coefficients and their asymptotics}

\subsection{Norm of the final polynomial in a block}\label{app:links}

The coefficient $b_{N_k}$ is the ratio of the norms of the first residual of block $k$ and the last residual of block $k-1$. The latter norm involves a measure on $2k$ points. Denote these nodes by $\omega_i\in\{\pm2,\pm6,\ldots,\pm(4k-2)\}$, their weights by $m_i>0$, and define
\begin{equation}
 Q_k(\omega)=\prod_{r=0}^{k-1}[\omega^2-(4r+2)^2].
\end{equation}
This is the monic polynomial of degree $2k$ with the nodes as its zeros. Since the zeros are simple, any polynomial of degree at most $2k-1$ is uniquely determined by its nodal values. Lagrange interpolation gives
\[
 p(\omega)=\sum_i p(\omega_i)
 \frac{Q_k(\omega)}{(\omega-\omega_i)Q_k'(\omega_i)}.
\]
The quotient $Q_k(\omega)/(\omega-\omega_i)$ is monic of degree $2k-1$. Writing $p_i=p(\omega_i)$, the polynomial $p$ is monic of degree $2k-1$ if and only if
\[
 \sum_i\frac{p_i}{Q_k'(\omega_i)}=1.
\]
Among such polynomials, the monic orthogonal polynomial has the smallest squared norm. Any other monic polynomial of the same degree differs from it by a polynomial of degree at most $2k-2$, which is orthogonal to it. Finding the norm is thus equivalent to minimizing $\sum_i m_ip_i^2$ under the single linear constraint. Writing the latter as the scalar product of two vectors and applying the Cauchy--Schwarz inequality gives
\[
 \begin{aligned}
 1&=\left(\sum_i\sqrt{m_i}p_i\frac{1}{\sqrt{m_i}Q_k'(\omega_i)}\right)^2\\
 &\leq\left(\sum_i m_ip_i^2\right)\left(\sum_i\frac{1}{m_iQ_k'(\omega_i)^2}\right).
 \end{aligned}
\]
Equality occurs for $p_i\propto[m_iQ_k'(\omega_i)]^{-1}$, with the proportionality constant fixed by the monic constraint. The desired squared norm is therefore
\begin{equation}
 h_{2k-1}^{(k-1)}=\left[2\sum_{r=0}^{k-1}\frac{1}{W_{k-1,r}Q_k'(4r+2)^2}\right]^{-1}.
\end{equation}
We have substituted $m_i=W_{k-1,r}$ and used equality of the weights and squared derivatives at positive and negative frequencies.

The relation $P_k=P_{k-1}Q_k$ connects the amplitudes of
neighboring blocks. At $q=2r+1$ with $r<k$, Eq.~\eqref{qa:A} gives
\[
 \frac{A_{k,r}}{A_{k-1,r}}
 =12q^2\prod_{\substack{0\leq\ell<k\\\ell\ne r}}
 [4q^2-(4\ell+2)^2].
\]
At $\omega=2q$ only the derivative of the factor $\omega^2-4q^2$
contributes to $Q_k'$, giving $4q$ times the product above. Hence
\begin{equation}\label{qa:alpha-recursion}
 A_{k,r}=3(2r+1)Q_k'(4r+2)A_{k-1,r},\qquad 0\leq r<k.
\end{equation}
Squaring this relation and including the factorial ratio between the adjacent blocks in Eq.~\eqref{qa:W}, we obtain
\[
 \frac{W_{k,r}}{W_{k-1,r}}=9(2r+1)^2Q_k'(4r+2)^2(k+r+1)(k-r).
\]
The measure of the initial direction $:S_j:_v$ in block $j$ is $\gamma_j\nu_j$, with $\gamma_j=2^{-2j-2}(2c)^{2j+1}$, by Eqs.~\eqref{qa:seed-Fourier} and~\eqref{qa:Wick-norm}. Including the leading coupling powers of the residuals, their squared norms are
\begin{align*}
 \|V_{N_k}\|_\beta^2&=g^{2k}\gamma_k\,2\sum_{r=0}^k W_{k,r}\,[1+O(g)],\\
 \|V_{N_k-1}\|_\beta^2&=g^{2k-2}\gamma_{k-1}h_{2k-1}^{(k-1)}[1+O(g)].
\end{align*}
Their ratio, using $\gamma_k/\gamma_{k-1}=c^2$ and the weight relation above, gives
\begin{equation}
 b_{N_k}^{\,2}=4g^2c^2
 \left(\sum_{r=0}^kW_{k,r}\right)
 \left(\sum_{r=0}^{k-1}\frac{9(2r+1)^2(k+r+1)(k-r)}{W_{k,r}}\right)+O(g^3).
\end{equation}
Taking the positive square root and using
$2c=\operatorname{csch}\beta$ yields Eq.~\eqref{qa:links}.

\subsection{Endpoint weights at large order}\label{app:weight-asymptotics}

To compare adjacent weights, write $q_t=2t+1$. The differences
of squared frequencies in Eq.~\eqref{qa:A} factor as
$4q_t^2-4q_\ell^2=16(t-\ell)(t+\ell+1)$. Define
\[
 B_j(t)=\prod_{\substack{0\leq\ell<j\\\ell\ne t}}
 (4q_t^2-4q_\ell^2),\qquad 1\leq j\leq k.
\]
Each difference occurs $k-\ell$ times, so
\[
 A_{k,t}=8^{-t}(12q_t^2)^{k-t}\prod_{j=1}^k B_j(t).
\]
For $j\leq t$ no factor is omitted and $B_j(t)=16^j(t+j)!/(t-j)!$.
For $j>t$ we omit $\ell=t$ and obtain
$|B_j(t)|=16^{j-1}(j-1-t)!(t+j)!/(2t+1)$.
Consequently, for $1\leq r\leq k$,
\[
 \left|\frac{B_j(r-1)}{B_j(r)}\right|=
 \begin{cases}
 (r-j)/(r+j), & j<r,\\
 [16(2r)(2r-1)]^{-1}, & j=r,\\
 \dfrac{j-r}{j+r}\dfrac{2r+1}{2r-1}, & j>r.
 \end{cases}
\]
Multiplying the three contributions and including the ratio of the prefactors $8^{-t}(12q_t^2)^{k-t}$ gives
\begin{equation}
 \left|\frac{A_{k,r-1}}{A_{k,r}}\right|=
 \frac{6(2r-1)(r-1)!r!(k-r)!}{(k+r)!}
 \left(\frac{2r-1}{2r+1}\right)^{k-r}.
\end{equation}
Squaring and including the factorial ratio $(k-r+1)/(k+r+1)$ in Eq.~\eqref{qa:W}, we obtain
\begin{equation}\label{qa:adjacent-weights}
 \frac{W_{k,r-1}}{W_{k,r}}=
 \left[\frac{6(2r-1)}{r\binom{k}{r}\binom{k+r}{r}}\right]^2
 \frac{k-r+1}{k+r+1}\left(\frac{2r-1}{2r+1}\right)^{2(k-r)}.
\end{equation}
At the outermost pair, $r=k$, Stirling's formula $\binom{2k}{k}\sim4^k/\sqrt{\pi k}$ gives Eq.~\eqref{qa:outer-ratio}. For $1\leq r<k$, the binomial coefficients are at least $k$ and $k+1$, respectively, $(2r-1)/r<2$, and the remaining factors do not exceed one. The ratio is thus bounded by $\delta_k=144/[k^2(k+1)^2]$. For sufficiently large $k$ with $\delta_k<1$, repeated application gives
\[
 \sum_{r=0}^{k-2}W_{k,r}\leq W_{k,k-1}\sum_{j\geq1}\delta_k^j
 =O(k^{-4}W_{k,k-1}).
\]
This is the reason the two outermost frequency pairs determine the leading large-order behavior of the first two coefficients in a block.

The two sums in Eq.~\eqref{qa:links} probe opposite ends of the block spectrum.
The first equals $W_{k,k}[1+O(\rho_k)]$ by the preceding estimate.
In the second, $(k+r+1)(k-r)=k(k+1)-r(r+1)$ and
$W_{k,0}/W_{k,r}\leq\delta_k^r$ for $r<k$.
Relative to the $r=0$ term, the remaining terms therefore contribute at most
$\sum_{r\geq1}(2r+1)^2\delta_k^r=O(k^{-4})$.
Since $\rho_k$ is exponentially small, we obtain
\begin{equation}\label{qa:endpoint-dominance}
 C_k^2=9k(k+1)\frac{W_{k,k}}{W_{k,0}}\bigl[1+O(k^{-4})\bigr].
\end{equation}

The formulas for $B_j(k)$ and $B_j(0)$ give the amplitude ratio
\[
 \mathcal R_k=\left|\frac{A_{k,k}}{A_{k,0}}\right|
 =6^{-k}\prod_{j=1}^k\frac{(k+j)!}{(k-j)!(j-1)!j!}.
\]
Cancelling the common factorials in successive products and using
Eq.~\eqref{qa:W} gives
\begin{equation}\label{qa:endpoint-ratio}
 \frac{\mathcal R_k}{\mathcal R_{k-1}}=\frac{k}{12}\binom{2k}{k}^{\!2},
 \qquad \mathcal R_0=1,\qquad
 \frac{W_{k,k}}{W_{k,0}}=\binom{2k+1}{k}\mathcal R_k^2.
\end{equation}
Stirling's expansion yields
\[
 \log\frac{\mathcal R_j}{\mathcal R_{j-1}}
 =j\log16-\log(12\pi)-\frac{1}{4j}+O(j^{-3}).
\]
Summing from $j=1$ to $k$ gives
$\log \mathcal R_k=k(k+1)\log4-k\log(12\pi)-\tfrac14\log k+O(1)$.
The factor $3\sqrt{k(k+1)\binom{2k+1}{k}}$ relating $\mathcal R_k$ to $C_k$
at leading order contributes $k\log2+\tfrac34\log k+O(1)$ to the logarithm.
Adding these terms gives
\[
 \log C_k=k^2\log4+k\log\!\left(\frac{2}{3\pi}\right)
 +\tfrac12\log k+O(1),
\]
as stated in Eq.~\eqref{qa:C-asymptotic}.

\phantomsection
\addcontentsline{toc}{section}{References}
\IfFileExists{utphys.bst}{\bibliographystyle{utphys}}{\bibliographystyle{unsrt}}
\bibliography{ReferenceLanczos}
\end{document}